\ifdefined\pdfminorversion\pdfminorversion=7\fi
\documentclass[aps,prfluids,10pt,twocolumn,floatfix,amsmath,amssymb,longbibliography]{revtex4-2}

\usepackage{lmodern}
\usepackage{graphicx,bm}
\usepackage{xcolor}
\usepackage{tikz}
\usetikzlibrary{arrows.meta}
\usepackage[hidelinks]{hyperref}
\usepackage[percent]{overpic}
\usepackage{booktabs}
\usepackage{amsmath}
\usepackage{appendix}
\usepackage{cancel}
\graphicspath{{figures/}}

\newcommand{\vf}{\mathbf{v}_f}
\newcommand{\vs}{\mathbf{v}_s}

\newcommand{\vm}{\mathbf{v}_m}

\newcommand{\phif}{\phi_f}
\newcommand{\phis}{\phi_s}

\newcommand{\De}{\mathrm{De}}

\newcommand{\Gs}{\mathcal G_s}
\newcommand{\Ls}{\mathcal L_s}
\newcommand{\Vs}{\mathcal V_s}
\newcommand{\Vlam}{\mathcal V_\lambda}
\newcommand{\Kcomp}{\mathcal K_{\mathrm{comp}}}
\newcommand{\Vcomp}{\mathcal V_{\mathrm{comp}}}
\newcommand{\Kcritcol}{\mathcal K_{\mathrm{comp,crit}}^{\mathrm{col}}}
\newcommand{\Ccol}{\mathcal C_{\mathrm{col}}}

\begin{document}
\lefthyphenmin=2\relax
\righthyphenmin=3\relax
\title{Squeezing flow in a poroelastic medium between a rigid particle and a plane}

\author{Yuan-Nan Young$^{1}$}
\email[Corresponding author:\ ]{yyoung@njit.edu}
\author{James J. Feng$^{2,3}$}
\affiliation{$^{1}$Department of Mathematical Sciences, New Jersey Institute of Technology, Newark, New Jersey, 07102, USA}
\affiliation{$^{2}$Department of Mathematics, University of British Columbia, Vancouver, Canada BC V6T 1Z2}
\affiliation{$^{3}$Department of Chemical and Biological Engineering, University of British Columbia, Vancouver, Canada BC V6T 1Z3}
\date{December 30, 2026}

\begin{abstract}
\setlength{\baselineskip}{14pt}
We study squeezing flow in a poroelastic medium as a rigid sphere moves
under a constant load toward a planar wall, expelling pore fluid and
deforming the solid skeleton. In the lubrication limit, we derive a model that couples pore
pressure, finite skeleton deformation, and relative phase motion, with
particle motion determined by the leading-order force balance.
We compare two networks whose elastic moduli differ by a
factor of ten, keeping all other material properties fixed.
In the stiff network the sphere slows to a stop at a finite
distance from the wall as the skeleton takes up the applied load.
The center pressure falls as the interstitial flow subsides.
A separate static calculation also gives the equilibrium gap at
which elastic stress alone supports the load. At small strain
the distance the sphere travels before arrest is inversely
proportional to the compressional modulus.
By treating the network as a set of vertical columns that compress
in one dimension, we estimate the minimum stiffness required for arrest
before local fluid depletion.
In the soft network the sphere continues to descend, and the
minimum fluid fraction on the axis falls toward zero.
The center pressure rises even as the fluid carries a decreasing
share of the load.
For both constant interphase friction and the Kozeny--Carman
permeability law, fluid depletion cannot occur in finite time if
the divergence of the fluid velocity stays bounded above.
\end{abstract}
\maketitle
\newpage
\section{Introduction}

Squeezing flows arise when particles approach nearby boundaries. In a
Newtonian fluid, the narrowing gap increases lubrication resistance and
slows the normal approach of a force-driven particle toward a rigid wall
\cite{brenner1961slow,cox1967slow,adamczyk1983resistance,stone2005lubrication,fonceca2022motion}.
For active particles, this resistance competes with propulsion and
gravity. Hydrodynamic and chemical interactions with the wall can then
produce hovering or sliding
\cite{ruehle2018gravity,das2020floor,shum2025hydrodynamic}.
The medium rheology also matters. Shear-dependent viscosity alters
confined drainage \cite{despeyroux2012slow}, while viscoelastic relaxation
and normal stresses change the resistance to normal approach
\cite{ruangkriengsin2024translation}. Nonlinear rheology can also couple
rotation to translation near a wall \cite{chen2021wall}. In a poroelastic
medium, an additional mechanism enters because the permeating fluid and
deformable network share the applied load.

Squeezing flow in a poroelastic medium is relevant to motion in
cytoplasm, where a viscous fluid
permeates a cytoskeletal network. 
Cortical contractions drive cytoplasmic flow in starfish
oocytes~\cite{klughammer2018cytoplasmic}, and active diffusion
helps center large objects in mouse oocytes~\cite{colin2020active}.
In \textit{Drosophila} embryos, nuclei reach the posterior pole
during germ cell formation~\cite{kilwein2025formation}.
As a nucleus approaches the cortex, it may compress the
intervening cytoplasm.
%
Local deformation can drive fluid
redistribution and poroelastic relaxation
\cite{mitchison2008implications,moeendarbary2013cytoplasm,mogilner2018intracellular}.
The response depends on the distance over which fluid must move and the
time available for drainage.

\begin{figure*}[tp]
\centering
\resizebox{.965\textwidth}{!}{%
\begin{tikzpicture}[x=1cm,y=1cm,>=Latex,font=\small,
      boundary/.style={draw=black!85,line width=.95pt},
      dimension/.style={draw=black,line width=.75pt,<->,shorten >=.8pt,shorten <=.8pt},
      flow/.style={draw=blue!60!black,line width=.85pt,->}]
\begin{scope}
  \node[anchor=north west,font=\bfseries] at (-3.24,4.99) {(a)};
  \fill[blue!10] (-2.72,0) rectangle (2.72,3.67);
  \draw[boundary,fill=black!7] (0,2.12) circle (1.43);
  \draw[dashed,black!45] (0,-.08) -- (0,3.55);
  \draw[boundary] (-3,0)--(3,0);
  \fill[black!13] (-3,-.15) rectangle (3,-.02);
  \draw[->,line width=1.3pt,black] (0,4.82)--(0,3.64)
      node[midway,right=2pt] {$F_0$};
  \draw[->,line width=.78pt] (0,2.12)--(1.210,2.878)
      node[midway,above left=-.3pt] {$R$};
  \fill (0,2.12) circle (.04);
  \node at (0,1.58) {Rigid sphere};
  \draw[dimension] (0,0)--(0,.69) node[midway,right,black] {$H(t)$};
  \node[align=center,font=\footnotesize] at (-1.89,.71) {Poroelastic\\medium};
  \node at (0,-.47) {Rigid wall};
\end{scope}
\begin{scope}[shift={(8.1,0)}]
  \node[anchor=north west,font=\bfseries] at (-4.7,4.99) {(b)};
  \fill[black!7] (-3.82,4.33)--(3.82,4.33)--(3.82,2.61386)
    parabola bend (0,.95) (-3.82,2.61386)--cycle;
  \fill[blue!10] (-3.82,0)--(-3.82,2.61386) parabola bend (0,.95)
        (3.82,2.61386)--(3.82,0)--cycle;
  \draw[boundary] (-3.82,2.61386) parabola bend (0,.95) (3.82,2.61386);
  \draw[boundary] (-4.02,0)--(4.02,0);
  \fill[black!13] (-4.02,-.15) rectangle (4.02,-.02);
  \draw[dashed,black!55] (0,-.11)--(0,4.33);
  \foreach \x in {-3.82,3.82} {
    \draw[blue!60!black,dashed,line width=.7pt] (\x,0)--(\x,2.61386);
    \foreach \y in {.58,1.27,1.96} \draw[flow] ({.89*\x},\y)--({1.13*\x},\y);
  }
  \draw[->,thick] (-4.56,0)--(-4.56,3.75) node[left] {$z$};
  \draw[->,thick] (0,-.30)--(4.27,-.30) node[right] {$r$};
  \draw (0,-.24)--(0,-.36) node[below] {$0$};
  \draw (3.82,-.24)--(3.82,-.36) node[below] {$L$};
  \draw[dimension] (0,0)--(0,.95) node[midway,right,black] {$H(t)$};
  \draw[dimension] (2.03,0)--(2.03,1.420) node[midway,right,black] {$h(r,t)$};
  \node[align=center] at (-1.93,.55) {Skeleton and\\pore fluid};
  \node[fill=black!7] at (0,3.64) {Rigid sphere};
  \node[fill=black!7] at (0,2.62) {$h(r,t)=H(t)+r^2/(2R)$};
  \draw[->,black,line width=.65pt] (4.62,3.02) -- (3.83,2.34);
  \node[font=\footnotesize,text=black,anchor=south] at (4.62,3.02) {$p=0$};
\end{scope}
\end{tikzpicture}%
}
\caption{(a) A constant force $F_0$ drives a sphere of radius $R$
toward a rigid wall through a poroelastic layer. (b) Meridional section
of the gap, with the vertical scale exaggerated. The minimum gap $H(t)$
is measured on the axis and $h(r,t)$ is the local gap. At $r=L$ the
fluid drains at ambient pressure and the skeleton is fixed radially.
Arrows at the rim indicate outward flow.}
\label{fig:schematics}
\end{figure*}
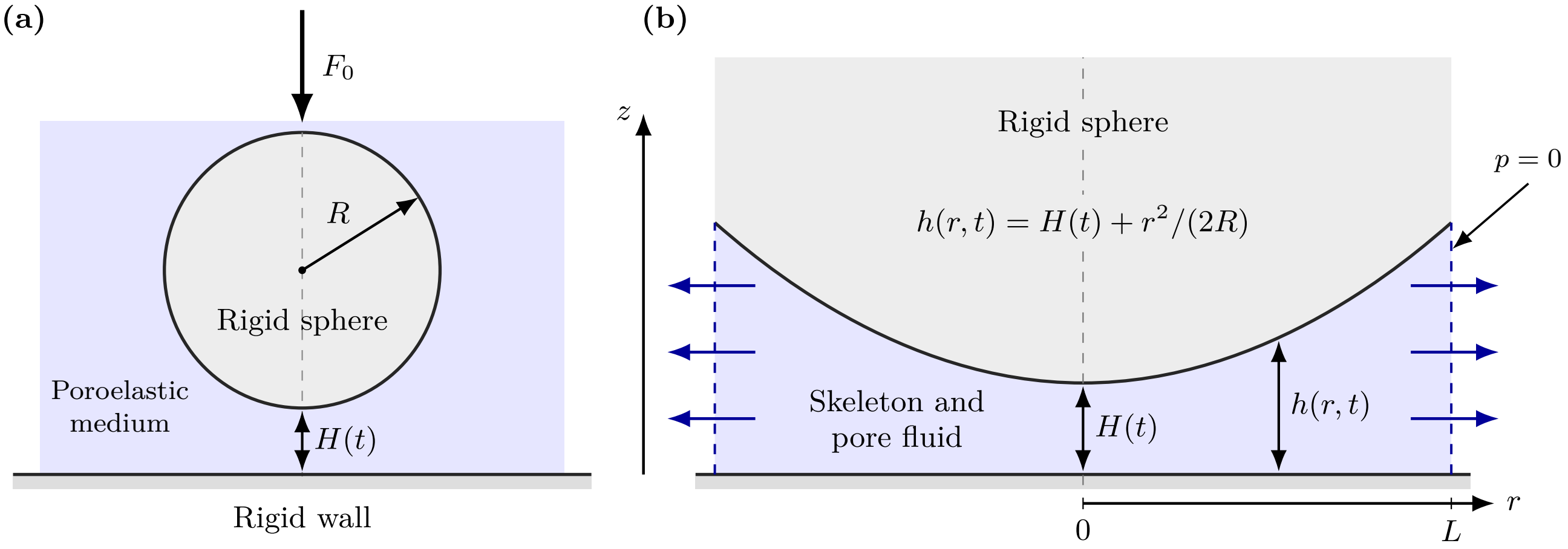

Poroelastic relaxation has been studied in the context of indentation
of porous materials. Drainage relaxes the force at fixed indentation depth
\cite{hu2011poroelastic,chan2012spherical}, while constant-load
indentation deepens as support shifts from pore pressure to elastic
stress \cite{delavoipiere2016poroelastic}. Large-deformation
consolidation couples compression, porosity, and transport
\cite{macminn2016large}, while flow-induced compaction alters
permeability and hydraulic resistance
\cite{hewitt2016flow,paterson2019flow,xu2024hystereses}.
Pascovici et al.~\cite{pascovici2010impact} studied the impact
of a rigid sphere on a highly compressible porous layer saturated
with a Newtonian liquid. They assumed that the elastic force of
the skeleton was negligible compared with the hydrodynamic force
generated by fluid drainage.

Here we study squeezing flow in a poroelastic medium as a constant
force drives a sphere toward a planar wall. To determine how the
two phases share the load, we retain viscous shear in the pore
fluid and both elastic and viscous stresses in the skeleton.
The curved gap between the sphere and the wall raises two related
questions. As fluid drains and the skeleton takes up more of the load,
does the pressure on the axis rise or fall? Can the skeleton arrest
the sphere while fluid remains everywhere in the gap, or does the
network instead approach local fluid depletion?

We take both surfaces to be rigid to isolate the effects of
fluid drainage and finite deformation of the skeleton in the
intervening layer.
The layer is confined laterally by a rigid porous ring
through which the interstitial fluid drains, as in
radial drainage experiments on the consolidation of
clays~\cite{mckinlay1961radial}.

We compare two networks that differ only in their elastic moduli.
In the stiffer network the center pressure falls as the
sphere slows to a stop at a finite gap. In the softer network
the sphere continues to descend and the center pressure rises
even as the fluid carries less of the load.

Section~\ref{sec:problem_formulation} gives the model, lubrication
approximation, and numerical method. Section~\ref{sec:transient_drainage}
follows drainage in the soft network, compares its center pressure with
the Newtonian result, and examines whether the fluid fraction
can reach zero in finite time.
Section~\ref{sec:eq_scaling} describes the approach to arrest
in the stiff network, explains the decline in center pressure and
relates the equilibrium gap to stiffness. A vertical-column
approximation then estimates the minimum stiffness required for arrest
before local fluid depletion.
Section~\ref{sec:discussions} summarizes the findings and provides a discussion on future directions.
\section{Problem formulation\label{sec:problem_formulation}}

We consider a rigid sphere moving under a constant force of magnitude
$F_0$ toward a planar wall through a poroelastic medium
(Fig.~\ref{fig:schematics}).
We use cylindrical coordinates $(r,\theta,z)$ and assume axisymmetric motion
without swirl. We take the $z$ axis normal to the wall and refer to
this direction as vertical. With the wall at $z=0$,
the particle surface defines the local gap
\begin{equation}
{h(r,t)}
=
H(t)+R-\sqrt{R^2-r^2}
\approx
H(t)+\frac{r^2}{2R},
\; r\ll R,
\label{eq:parabolic_gap_dim}
\end{equation}
where $R$ is the particle radius, $H(t)$ the minimum gap,
and $r$ the radial distance from the axis of symmetry. We use
the parabolic approximation throughout. The layer contains fluid of volume
fraction $\phif(r,z,t)$ and a skeleton of fraction $\phis=1-\phif$.
The phases share a common pore pressure and form an incompressible
volume-averaged mixture
\cite{young2019slightly,feng2020boundary,li2022arbitrary,xu2022comparison}.
Skeleton stress combines neo-Hookean elasticity with Kelvin--Voigt-type
viscosity, as specified below. We neglect chemical swelling and active stress. In the Stokes flow regime (no inertia), the phase momentum balances are
\cite{young2019slightly,feng2020boundary}
\begin{subequations}
\begin{align}
  \nabla\cdot\big[\phif(2\mu_e\mathbf e_f)\big]
  -\phif\nabla p
  -\xi_d\phis\phif(\vf-\vs) &=0,
  \label{eq:FY-fluid}\\
  \nabla\cdot(\phis\bm{\sigma}_s)
  -\phis\nabla p
  +\xi_d\phis\phif(\vf-\vs) &=0.
  \label{eq:FY-solid}
\end{align}
\end{subequations}

\begin{figure*}[tp]
  \centering
  \begin{overpic}[width=\linewidth]{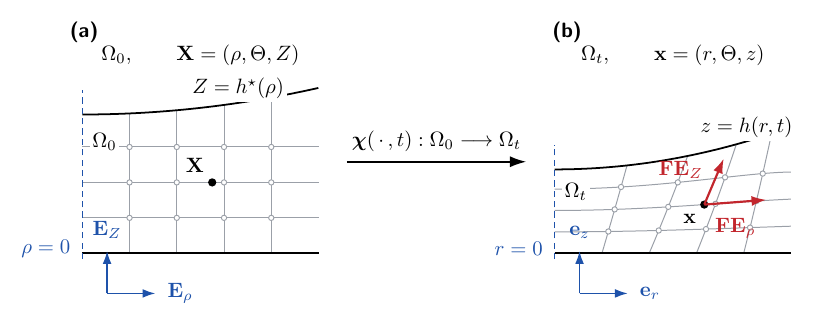}
  \end{overpic}
  \caption{Axisymmetric skeleton map
  \(\boldsymbol\chi:\Omega_0\to\Omega_t\), from (a) the reference
  configuration to (b) the current configuration. Matching grid lines
  identify the same material. In the absence of swirl, each point
  retains its azimuthal angle $\Theta$. The upper boundaries are
  \(Z=h^\star(\rho)\) and \(z=h(r,t)\).
  Blue arrows are fixed cylindrical basis vectors, whereas red arrows
  are material directions mapped under $\mathbf F$.
  \label{fig:skeleton_map}}
\end{figure*}

\noindent Here $\vf$ and $\vs$ are the phase velocities, $p$ is pore
pressure, $\mu_e$ is the effective Brinkman viscosity, and $\xi_d$ is
the interphase friction coefficient. We take $\xi_d$ to be constant in the drainage calculations.
The corresponding permeability varies with the fluid fraction.
In Sec.~\ref{subsec:porosity_dependent_drainage} we compare it with
the Kozeny--Carman permeability.
Opposite drag forces transfer
momentum between phases. The rate-of-strain tensors are evaluated
in the current configuration:
\begin{equation}
\mathbf e_\alpha
=\frac12\left[\nabla\mathbf v_\alpha
+(\nabla\mathbf v_\alpha)^{\mathsf T}\right],
\qquad \alpha=f,s.
\label{eq:strain_rate_strain_full_formulation}
\end{equation}

To describe skeleton deformation, let
$\mathbf x=\boldsymbol\chi(\mathbf X,t)$ map the reference position
$\mathbf X$ to its current position $\mathbf x$. In a meridional
plane, a material point initially at $(\rho,Z)$ moves to $(r,z)$
(Fig.~\ref{fig:skeleton_map}). The initial thickness at radius $\rho$
is $h^\star(\rho)=h(\rho,0)$. The deformation
gradient $\mathbf F$, local volume ratio $J$, and left Cauchy--Green
tensor $\mathbf B$ are
\begin{equation}
\mathbf F=\frac{\partial\boldsymbol\chi}{\partial\mathbf X},
\qquad J=\det\mathbf F>0,
\qquad \mathbf B=\mathbf F\mathbf F^{\mathsf T}.
\label{eq:deformation_measures_dim_formulation}
\end{equation}
We use a compressible neo-Hookean elastic energy per unit
reference solid volume~\cite{FEniCSHyperelasticity}. Including the
viscous contribution, the intrinsic skeleton stress excluding the
common pore pressure is
\begin{equation}
\bm{\sigma}_s
=
G(\mathbf B-\mathbf I)
+\lambda\ln J\mathbf I
+2\eta_s\mathbf e_s
+\lambda_v\operatorname{tr}(\mathbf e_s)\mathbf I,
\label{eq:kv_full_dim_formulation}
\end{equation}
where $G,\lambda$ are the elastic Lam\'e moduli, $\eta_s$ is
the skeleton shear viscosity, and $\lambda_v$ is the second skeleton viscosity.
The elastic stress depends on the deformation of the skeleton,
whereas the viscous stress depends on its current rate of deformation.
Near the reference volume, $|J-1|\ll1$, the logarithmic term satisfies
$\ln J=J-1+O((J-1)^2)$. At finite compression, the two forms
correspond to different volumetric energies. An energy $W(J)$ per unit
reference solid volume contributes $JW'(J)\mathbf I$ to the intrinsic
stress. Thus $W=\tfrac{\lambda}{2}(\ln J)^2$ gives the term in
Eq.~\eqref{eq:kv_full_dim_formulation}, whereas
$W=\lambda(J-1-\ln J)$ gives $\lambda(J-1)\mathbf I$
\cite{Eisentraeger2025Hyperelastic}. The total mixture stress
acting on the sphere is
$-p\mathbf I+2\mu_e\phi_f\mathbf e_f+\phi_s\bm\sigma_s$.

Fluid volume conservation, mixture incompressibility, and
material-map kinematics give
\begin{subequations}
\begin{align}
\partial_t\phif+\nabla\cdot(\phif\vf) &=0,
\label{eq:fluid_fraction_reduced_formulation}\\
\nabla\cdot(\phif\vf+\phis\vs) &=0,
\label{eq:mixture_incompressibility_reduced_formulation}\\
\partial_t\boldsymbol\chi(\mathbf X,t)
&=\vs(\boldsymbol\chi(\mathbf X,t),t),
\label{eq:skeleton_history_kinematics_reduced_formulation}
\end{align}
\end{subequations}
where the map derivative is taken at fixed reference position $\mathbf X$.
Mixture incompressibility constrains the combined phase flux; neither phase velocity need be divergence free.

Subtracting fluid conservation from mixture incompressibility gives
solid-volume conservation,
$\partial_t\phis+\nabla\cdot(\phis\vs)=0$.
Together with the material-map kinematics, conservation of solid volume yields
\begin{equation}
\phis(\boldsymbol\chi(\mathbf X,t),t)\,J(\mathbf X,t)
=\phi_s^\star(\mathbf X),
\label{eq:solid_volume_map_dim_formulation}
\end{equation}
where $\phi_s^\star$ is the solid fraction in the reference configuration.
Thus the skeleton contribution $\phi_s\bm{\sigma}_s$ to the
mixture stress contains the volume factor $1/J$ through
$\phi_s=\phi_s^\star/J$.
In the calculations we obtain the fluid fraction directly from the
skeleton map as $\phi_f=1-\phi_s^\star/J$.
For a circular cylinder approaching a plane wall, planar symmetry
replaces axial symmetry. A similar calculation can be performed
for the cylinder. Appendix~\ref{subsec:cylinder_sphere_comparison}
gives the relation between center pressure and hydraulic load and
derives the elastic force per unit length.

\subsection{Non-dimensionalization\label{subsec:nondim_twophase}}

The minimum gap $H_0$ in the stress-free initial state sets the
vertical length scale. The curvature term $r^2/(2R)$ in
Eq.~\eqref{eq:parabolic_gap_dim} becomes comparable to $H_0$ at
$r=O(\sqrt{RH_0})$. We therefore choose $L_0=\sqrt{RH_0}$ as the
radial length scale, so that $\epsilon=H_0/L_0=\sqrt{H_0/R}\ll1$.
We scale both $r$ and $\rho$ by $L_0$, and both $z$ and $Z$
by $H_0$. The same scales apply to the displacements $u_r=r-\rho$
and $u_z=z-Z$, respectively.
We denote dimensionless variables by tildes and take the normal
traction $N$ exerted by the skeleton to be positive in compression.
\begin{subequations}
\begin{align}
r&=L_0\tilde r,\;\; z=H_0\tilde z,\;\;
u_r=L_0\tilde u_r,\;\; u_z=H_0\tilde u_z,
\label{eq:length_displacement_scales_nd_fullstress}\\
v_{\alpha,r}&=U_0\tilde v_{\alpha,r},\;\;
v_{\alpha,z}=\epsilon U_0\tilde v_{\alpha,z},\label{eq:phase_velocity_scales}\\
t&=t_0\tilde t,\;\; t_0=L_0/U_0,
\label{eq:velocity_time_scales_nd_fullstress}\\
p&=P_0\tilde p,\;\;
\bm{\sigma}_s=P_0\tilde{\bm{\sigma}}_s,\;\; N=P_0\tilde N,
\label{eq:pressure_stress_scales_nd_fullstress}
\end{align}
\end{subequations}
where the characteristic stress $P_0=F_0/L_0^2$. Balancing the
vertical gradient of fluid shear stress and the radial pressure gradient sets
$U_0=P_0H_0^2/(\mu_e L_0)$, and the gap becomes
$\tilde h=\tilde H+\tilde r^2/2$.
The problem is governed by the following dimensionless groups:
\begin{equation}
\begin{aligned}
\Pi_\eta&=\frac{\mu_e}{\eta_s},&
\Lambda_f&=\frac{\xi_dH_0^2}{\mu_e},\\
\Lambda_s&=\frac{\xi_dH_0^2}{\eta_s},&
\De&=\frac{GL_0}{\eta_sU_0},\\
\Ls&=\frac{\lambda}{P_0},&
\Vlam&=\frac{\lambda_v}{P_0t_0}.
\end{aligned}
\label{eq:tangential_groups_nd_fullstress}
\end{equation}
Here $\Pi_\eta$ is the fluid-to-skeleton viscosity ratio,
$\Lambda_f,\Lambda_s$ compare drag with the respective viscous
stresses, and $\De=t_0/(\eta_s/G)$ is the flow time divided by the
skeleton shear-relaxation time. The coefficients $\Ls$ and $\Vlam$
measure the isotropic elastic and viscous stresses relative to $P_0$.
For later use, we define the corresponding shear coefficients
\begin{equation}
\Gs=\frac{G}{P_0}=\frac{\De\epsilon^2}{\Pi_\eta},
\qquad
\Vs=\frac{\eta_s}{P_0t_0}=\frac{\epsilon^2}{\Pi_\eta}.
\label{eq:retained_dimensionless_material_notation}
\end{equation}
The compressional modulus and viscosity that enter the
normal force balance are
\begin{equation}
\begin{aligned}
\Kcomp&=\frac{\lambda+2G}{P_0}=\Ls+2\Gs,\\
\Vcomp&=\frac{\lambda_v+2\eta_s}{P_0t_0}=\Vlam+2\Vs.
\end{aligned}
\label{eq:normal_coefficients_nd_fullstress}
\end{equation}
The fluid and mixture conservation equations retain the
forms in Eqs.~\eqref{eq:fluid_fraction_reduced_formulation}
and \eqref{eq:mixture_incompressibility_reduced_formulation},
with derivatives taken in scaled coordinates. We henceforth drop tildes
and use dimensionless variables unless stated otherwise.
The sphere approaches the wall at speed $U=-\dot H$, scaled
by the vertical velocity scale $\epsilon U_0$. The initial thickness is then
$h^\star(\rho)=1+\rho^2/2$.

\subsection{Lubrication approximation\label{subsec:lubrication_scaling}}
\label{subsec:normal_force_approximation}
For smooth fields in a thin gap, the vertical gradient of fluid
shear stress dominates the radial gradient of fluid normal viscous
stress. We therefore retain the vertical shear-stress gradient,
the radial pressure gradient, and interphase drag in the radial
momentum equation for the fluid. For the skeleton, we retain
the vertical shear-stress gradient and the contributions of the
radial and hoop normal stresses, evaluated from the
finite-deformation constitutive law in
Eq.~\eqref{eq:kv_full_dim_formulation}.

The dimensionless radial momentum equations are
\begin{subequations}
\begin{equation}
\partial_z(\phif\partial_z v_{f,r})
-\phif\partial_r p
-\Lambda_f\phif\phis(v_{f,r}-v_{s,r})=0,
\label{eq:fluid_mom_nd_fullstress}
\end{equation}
\begin{equation}
\begin{aligned}
&\frac{\Pi_\eta}{\epsilon}\partial_z(\phis\sigma_{s,rz})\\
&+\Pi_\eta\bigg[\partial_r(\phis\sigma_{s,rr})
 +\frac{\phis(\sigma_{s,rr}-\sigma_{s,\theta\theta})}{r}\bigg]\\
&-\Pi_\eta\phis\partial_rp
 +\Lambda_s\phif\phis(v_{f,r}-v_{s,r})=0.
\end{aligned}
\label{eq:solid_mom_nd_fullstress}
\end{equation}
\end{subequations}
No slip and impermeability at the wall and particle surface give
\begin{equation}
v_{f,r}=v_{s,r}=0
\qquad \text{at } z=0,{h(r,t)},
\label{eq:tangential_bc_fullstress}
\end{equation}
\begin{equation}
\begin{aligned}
v_{f,z}=v_{s,z}&=0 &&\text{at }z=0,\\
v_{f,z}=v_{s,z}&=\partial_t h &&\text{at }z=h(r,t).
\end{aligned}
\label{eq:normal_bc_fullstress}
\end{equation}
We next determine how much the pressure and the normal stress
in the skeleton vary across the gap. In the dimensionless current
coordinates $(r,z)$, the full normal fluid equation is
\begin{equation}
\begin{aligned}
 \phi_f\partial_zp=\epsilon^2\bigg\{
 &2\partial_z(\phi_f\partial_zv_{f,z})\\
 &+\frac1r\partial_r\left[
 r\phi_f(\partial_zv_{f,r}+\epsilon^2\partial_rv_{f,z})\right]\\
 &-\Lambda_f\phi_f\phi_s(v_{f,z}-v_{s,z})\bigg\}.
\end{aligned}
\label{eq:normal_fluid_scaled_p2}
\end{equation}
For smooth scaled fields with $\phi_f$ bounded away from zero and
$\Lambda_f=O(1)$, the pressure change across the film is $O(\epsilon^2)$.

The corresponding normal skeleton equation is
\begin{equation}
\begin{aligned}
 \partial_z(\phi_s\sigma_{s,zz})
 &+\frac{\epsilon}{r}\partial_r(r\phi_s\sigma_{s,rz})
 -\phi_s\partial_zp\\
 &+\epsilon^2\Lambda_f\phi_f\phi_s(v_{f,z}-v_{s,z})=0.
\end{aligned}
\label{eq:normal_skeleton_scaled_p2}
\end{equation}
To compare the shear term in Eq.~\eqref{eq:normal_skeleton_scaled_p2}
with the pressure gradient, we need the magnitude of $\sigma_{s,rz}$.
Its elastic part depends on how the material lines in
Fig.~\ref{fig:skeleton_map} deform.
With radial distances scaled by $L_0$ and heights by $H_0$, the physical
deformation gradient in orthonormal cylindrical bases is
\begin{equation}
\mathbf F=\begin{pmatrix}
 r_{,\rho}&0&r_{,Z}/\epsilon\\
 0&r/\rho&0\\
 \epsilon z_{,\rho}&0&z_{,Z}
\end{pmatrix}.
\label{eq:finite_map_compact}
\end{equation}
The shear component of $\mathbf B=\mathbf F\mathbf F^{\mathsf T}$ is therefore
\begin{equation}
 B_{rz}=\epsilon r_{,\rho}z_{,\rho}
             +\epsilon^{-1}r_{,Z}z_{,Z}.
 \label{eq:Brz_from_map}
\end{equation}
For an initially undeformed skeleton, we consider smooth motion
away from the rim on the radial scale $L_0$ over times $t=O(1)$,
with $\Vs$ of order unity and bounded away from zero.
Combining the kinematic, momentum and constitutive equations with
no slip at both rigid surfaces, we obtain $B_{rz}=O(\epsilon)$
and $\partial_z v_{s,r}=O(\epsilon^2)$
(Appendix~\ref{app:skeleton_shear}).
The shear stress therefore satisfies
\begin{equation}
 \epsilon\sigma_{s,rz}=\epsilon\Gs B_{rz}
     +\Vs(\partial_z v_{s,r}+\epsilon^2\partial_r v_{s,z})
     =O(\epsilon^2).
 \label{eq:normal_shear_scale_p2}
\end{equation}
Thus, to leading order, the normal momentum balances
\eqref{eq:normal_fluid_scaled_p2} and~\eqref{eq:normal_skeleton_scaled_p2}
reduce to
\begin{equation}
\partial_z p=0,
\qquad
\partial_z(\phis\sigma_{s,zz})=0.
\label{eq:normal_balance_leading_fullstress}
\end{equation}
Large lateral shear, rapidly varying fields, or a vanishing phase
fraction can invalidate this reduction.
\begin{table*}[!htbp]
\centering\footnotesize
\setlength{\tabcolsep}{5pt}
\renewcommand{\arraystretch}{1.05}
\setlength{\aboverulesep}{0.6ex}
\setlength{\belowrulesep}{0.9ex}
\begin{tabular}{p{0.22\textwidth}
                p{0.24\textwidth}
                p{0.43\textwidth}}
\toprule
Quantity & Value & Physical interpretation and literature context\\
\midrule
Initial geometry & $H_0/R=0.0075$\newline
$\epsilon=0.0866$ & Thin gap relative to the particle radius.\\
\midrule[0.3pt]
Elastic coefficients & $\Kcomp=0.060$ (softer)\newline
$\Kcomp=0.60$ (stiffer)\newline
$\Ls/\Gs=3$ & Tenfold stiffness contrast at fixed small-strain
Poisson ratio $0.375$, within the measured polyacrylamide
range $0.37$--$0.41$ \cite{Kalcioglu2012}.
The small-strain Young's moduli are $E_Y/P_0=0.033$ (softer)
and $0.33$ (stiffer), with $P_0=F_0/(RH_0)$.\\
\midrule[0.3pt]
Viscous coefficients & $\Pi_\eta=0.02$\newline
$\Vs=0.375$\newline $\Vlam=0$ & Skeleton shear viscosity is $50$ times
the fluid effective viscosity. The coefficient of the viscous
stress in one-dimensional compression is $\Vcomp=0.75$.\\
\midrule[0.3pt]
Interphase drag & $\Lambda_f=0.0225$\newline
$\Lambda_s=4.5\times10^{-4}$ & Weak drag relative to fluid shear
on the initial minimum gap scale.\\
\midrule[0.3pt]
Initial fluid fraction & $\phif=0.6$ & The initial solid fraction
is $\phi_0=0.4$. Water volume fractions
$0.6$--$0.7$ occur in hydrated polymer networks
\cite{AriasPonce2024HydrogelDevices}.\\
\midrule[0.3pt]
Outer radius & $L=5/\sqrt{3}$ & Finite patch with an open fluid
drainage boundary and a radially fixed skeleton rim.\\
\bottomrule
\end{tabular}
\caption{Dimensionless parameters for the soft and stiff networks
in Secs.~\ref{sec:transient_drainage} and~\ref{sec:eq_scaling}.
Only the elastic moduli differ between the two calculations.}
\label{tab:simulation_parameter_choices}
\end{table*}

With intrinsic skeleton stress positive in tension, its
compression-positive traction is
\begin{equation}
N(r,t):=-\phis(r,z,t)\sigma_{s,zz}(r,z,t).
\label{eq:def_N_fullstress}
\end{equation}
The traction $N$ is uniform through the thickness even when
$\phi_s$ and $\sigma_{s,zz}$ vary with height.
The center pressure $p_c(t)=p(0,t)$ has the same value at every height
on the axis. The vertical force from pressure and normal skeleton stress is
obtained by integration over the projected annular area $2\pi r\,dr$.
The normal fluid viscous stress and the vertical force from shear are
$O(\epsilon^2)$ on the pressure scale. We assume that any
region near the rim where the interior estimates fail has vanishing
relative width and bounded traction, so its contribution to the load
vanishes as $\epsilon\to0$. The leading-order load balance is
\begin{equation}
\begin{aligned}
 1&=F_{\rm hyd}+F_{\rm skel},\\
 F_{\rm hyd}&=2\pi\int_0^L p\,r\,dr,\qquad
 F_{\rm skel}=2\pi\int_0^L N\,r\,dr .
\end{aligned}
\label{eq:force_balance_nd_fullstress}
\end{equation}
Symmetry gives $v_{f,r}=v_{s,r}=\partial_r p=0$ on the axis.
At the outer radius $r=L$, the skeleton can slide vertically
along the porous ring, while the pore fluid drains at
ambient pressure. We therefore impose $v_{s,r}=0$ and $p=0$.
The same radial boundary conditions were used by Auton and
MacMinn~\cite{auton2017steady,auton2018transient}
in their studies of fluid injection into laterally
confined poroelastic cylinders.

\subsection{Numerical solution and parameter choices}
\label{subsec:numerical_overview}

We use a coupled finite-element and conservative transport calculation
to follow drainage at finite deformation. For the stiff network,
we also compute the equilibrium gap independently by solving the
static elastic problem. At small strain we derive how this gap depends
on stiffness.

At each time step we solve for both components of the skeleton
velocity, the radial fluid velocity, the pressure, the normal skeleton
traction and the sphere speed from the radial momentum equations
(Eqs.~\eqref{eq:fluid_mom_nd_fullstress} and \eqref{eq:solid_mom_nd_fullstress}),
the normal balances (Eq.~\eqref{eq:normal_balance_leading_fullstress}), the
phase-volume constraints (Eqs.~\eqref{eq:fluid_fraction_reduced_formulation}
and \eqref{eq:mixture_incompressibility_reduced_formulation}), and the
load balance (Eq.~\eqref{eq:force_balance_nd_fullstress}).
We use two meshes because the skeleton moves radially while
fluid drains through it. The triangular mesh follows the skeleton
and gives the deformation of each material element. On the
quadrilateral mesh, fixed radial nodes allow us to balance the
fluid volume in each annulus as its height changes. The nodes move
vertically at fixed $z/h$. Integrating over intersections of the meshes
transfers solid content to the fluid cells. We advance the material
map and gap by forward Euler and use fluid conservation to find
the volume of fluid crossing each moving face between vertically
adjacent cells.
We use $33\times33$ nodes and $\Delta t=0.003125$
for both drainage histories in the main text.
Appendix~\ref{app:semi_discrete_solution} describes the numerical
method and tests it against a known solution. Time-step and
mesh refinement confirm that the calculations adequately resolve
the gap, the center pressure and the transfer of load to the skeleton.

All drainage calculations start with an undeformed, stress-free network of
uniform solid fraction $\phi_s^\star=\phi_0=0.4$.
We first follow drainage in a soft network
($\Kcomp=0.060$, $\De=0.032$). We then increase both elastic moduli
tenfold at fixed $\lambda/G=3$ to obtain the stiff network
($\Kcomp=0.60$, $\De=0.32$). This comparison isolates the effect
of stiffness on how the two phases share the load.
Table~\ref{tab:simulation_parameter_choices} lists the dimensionless
parameters used in the calculations.

\begin{figure*}[htp]
\centering
\includegraphics[width=\textwidth]{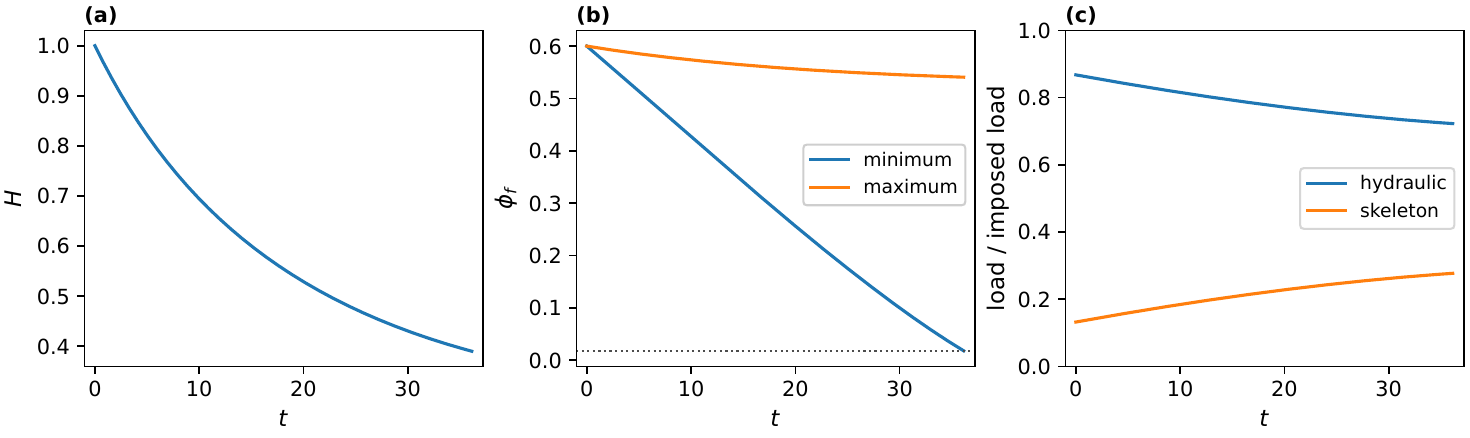}
\caption{Drainage in the soft network ($\Kcomp=0.060$).
(a) Minimum gap. (b) Minimum and maximum fluid volume fractions.
The dotted line marks the numerical cutoff $0.018$.
(c) Shares of the applied load supported by pore pressure and the skeleton.}
\label{fig:soft_fine}
\end{figure*}

\begin{figure*}[htp]
\centering
\includegraphics[width=0.88\textwidth]{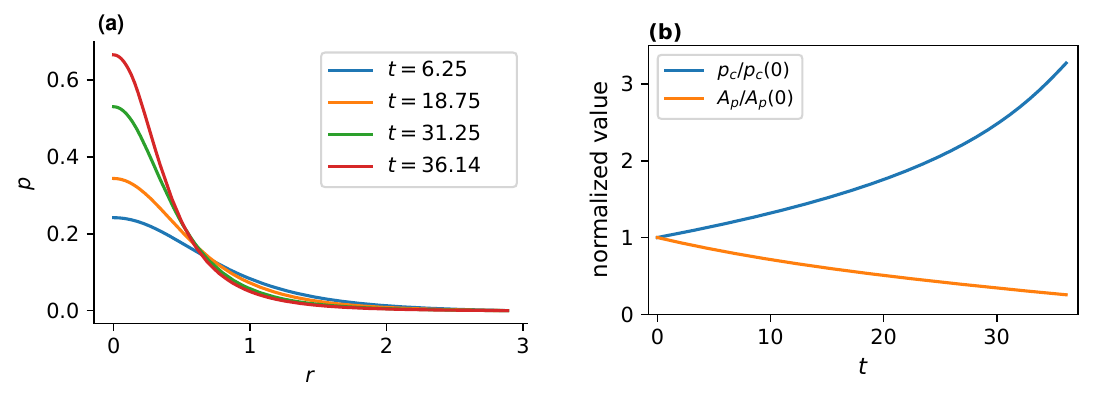}
\caption{Pressure in the soft network. (a) Radial pressure profiles at
$t=6.25$, $18.75$, $31.25$, and $36.14$. (b) Center pressure and
effective pressure-bearing area, each divided by its initial value.}
\label{fig:soft_porosity_pressure}
\end{figure*}

\section{Soft network: continued drainage and pressure evolution}
\label{sec:transient_drainage}

\subsection{Drainage, load sharing, and center pressure}
\label{subsec:pressure_reversal_Kcrit}

As fluid drains from the soft network ($\Kcomp=0.060$), the minimum
gap decreases to $H=0.390$ at $t=36.14$ [Fig.~\ref{fig:soft_fine}(a)].
The minimum fluid fraction falls from $0.60$ to about
$0.018$, only $3\%$ of its initial value, while the maximum stays above $0.54$
[Fig.~\ref{fig:soft_fine}(b)]. The skeleton takes up an increasing
share of the load, although pore pressure still carries about
$72\%$ of the applied load at this time
[Fig.~\ref{fig:soft_fine}(c)].

How can the pressure rise on the axis
[Fig.~\ref{fig:soft_porosity_pressure}(a)] as the fluid carries
less of the load? At any radius $r>0$, the descending sphere
displaces a volume $\pi r^2 U$ per unit time. By mixture
incompressibility this is the net outward volume rate of fluid
and skeleton together through the cylindrical surface of area
$2\pi r h$. The mean radial mixture velocity is therefore
$Ur/(2h)$. The gap narrows most in fractional terms near the
axis, but the sphere also slows down.
To understand the pressure rise, we need to know how the
hydraulic load is distributed over the sphere.

The radial pressure profiles become taller and narrower.
To characterize the distribution of the hydraulic load, we
define the effective pressure-bearing area by
\begin{equation}
 A_p(t)=2\pi\int_0^L\frac{p(r,t)}{p_c(t)}\,r\,dr.
 \label{eq:pressure_support_area_definition}
\end{equation}
This is the area that would carry the same hydraulic load if the
pressure were uniform and equal to $p_c$, so $p_c=F_{\rm hyd}/A_p$.
By the end of the soft-network calculation the hydraulic load
retains about $83\%$ of its initial value, but the effective area
has fallen to about one quarter of its initial value
[Figs.~\ref{fig:soft_fine}(c) and~\ref{fig:soft_porosity_pressure}(b)] as
the center pressure rises to about $3.3$ times its initial value.

\begin{figure*}[htp]
\centering
\includegraphics[width=0.91\textwidth]{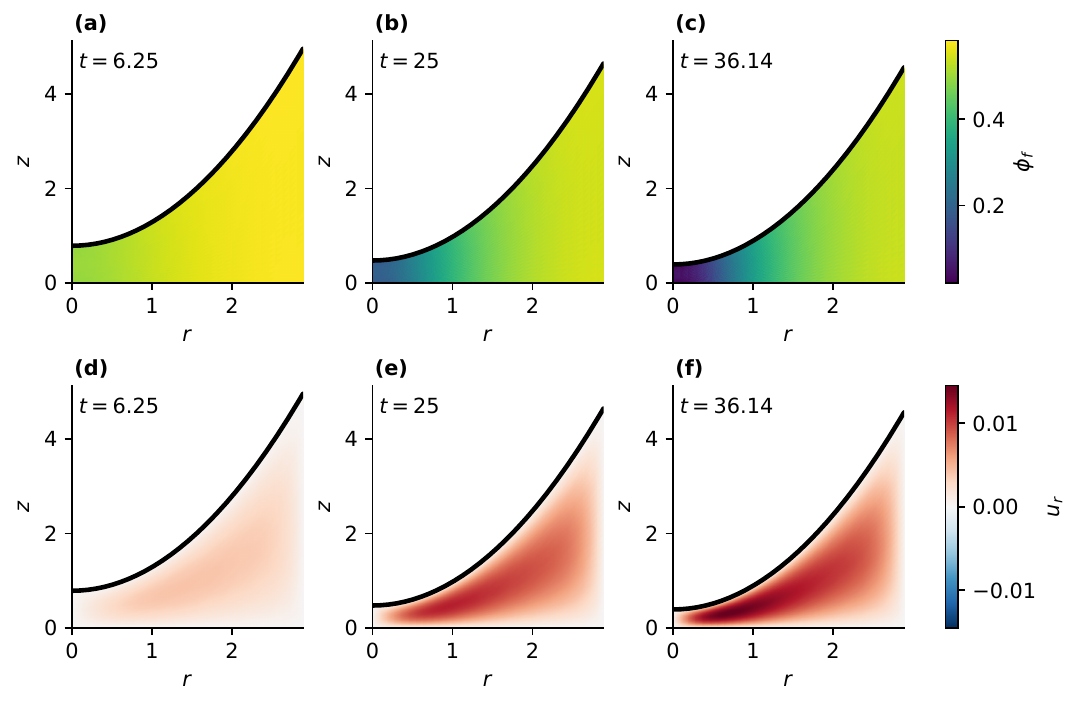}
\caption{Fluid fraction and radial displacement in the soft network
at $t=6.25$, $25$, and $36.14$, from left to right.
(a)--(c) Fluid volume fraction $\phi_f$, color-coded by the average over each deformed cell of the skeleton-following (material) mesh.
(d)--(f) Radial skeleton displacement $u_r=r-\rho$.
The thick solid curves mark the upper rigid boundary.
Each row has common coordinate and color limits.
}
\label{fig:drainage_dynamics_phif}
\end{figure*}

A useful comparison is the approach of the same sphere under a unit
load in a Newtonian fluid~\cite{stone2005lubrication}. The fluid
pressure now carries the entire load at every gap height. With no slip
and $p_N(L)=0$, its radial flux satisfies
$-h^3\partial_r p_N/12=Ur/2$. Integrating for the pressure and load gives
\begin{equation}
\begin{aligned}
 p_N(r)&=3U\big[h(r)^{-2}-h(L)^{-2}\big],\\
 F_N&=\frac{6\pi U}{H}\left(\frac{L^2}{L^2+2H}\right)^2 .
\end{aligned}
\label{eq:newtonian_finite_resistance}
\end{equation}
For $L^2/H\gg1$, the leading resistance is $F_N/U=6\pi/H$,
as in Stone's lubrication result~\cite{stone2005lubrication}.
Under unit load the center pressure is
\begin{equation}
 p_{c,N}=\frac{1}{2\pi H}+\frac{2}{\pi L^2}.
 \label{eq:newtonian_finite_unit_load}
\end{equation}
The effective area is $A_{p,N}=1/p_{c,N}=2\pi H L^2/(L^2+4H)$.
As the gap narrows, the same load acts over a smaller area, so the
center pressure rises. A similar concentration of pressure occurs
in the soft network, where the fluid still supports most of the load.
At $t=35.86$ the soft network has a center
pressure $p_c\simeq0.66$ at $H\simeq0.39$. At the same gap and load,
Eq.~\eqref{eq:newtonian_finite_unit_load} gives $p_{c,N}\simeq0.48$.
In the soft network the pore fluid carries about $72\%$ of the load
over an effective area only $53\%$ as large as $A_{p,N}$. Consequently,
$p_c/p_{c,N}\simeq0.72/0.53\simeq1.36$, a $36\%$ increase in center
pressure relative to the Newtonian fluid.

In confined indentation~\cite{delavoipiere2016poroelastic},
the pressure within the contact of radius $a_{\rm c}$ satisfies
$p/p_c=1-(r/a_{\rm c})^2$. Integrating over the contact gives
$A_p=\pi a_{\rm c}^2/2$. As indentation proceeds, the contact
area grows and the skeleton takes up more of the load. Both effects
lower the center pressure.

The fluid fraction is lowest on the axis ($r=0$) below the sphere
and increases toward the rim
[Fig.~\ref{fig:drainage_dynamics_phif}(a)--(c)].
By solid conservation, $\phi_f=1-\phi_0/J$, so the drop
in fluid fraction on the axis measures the local loss of volume.
Panels (d)--(f) also show that the skeleton moves outward between the
rigid surfaces. At $t=36.14$ the largest displacement is of order
$10^{-2}$ in units of $L_0$, comparable to $\epsilon^2=0.0075$ for
this gap geometry.

\begin{figure*}[htp]
\centering
\includegraphics[width=\linewidth]{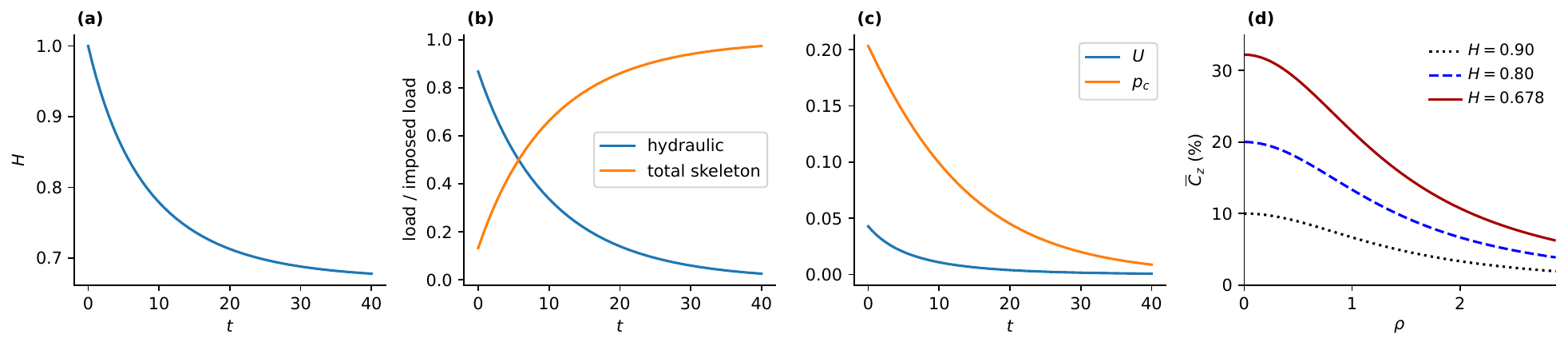}
\caption{Stiff network ($\Kcomp=0.60$). (a) Minimum gap $H(t)$ through
$t=40$. (b) Hydraulic and skeleton fractions of the imposed load.
(c) Approach speed $U$ and center pressure $p_c$.
(d) Mean vertical shortening of material lines at initial radius
$\rho$ for three values of $H$ along the trajectory in (a)
[Eq.~\eqref{eq:mean_shortening}].}
\label{fig:elastic_arrest_history}
\end{figure*}

\subsection{Can fluid depletion occur in finite time?}
\label{subsec:porosity_dependent_drainage}

To determine how fast the network loses fluid as it compresses,
we follow a material point of the skeleton.
Let $\mathbf q=\phi_f(\vf-\vs)$ be the fluid volume flux relative
to the skeleton and $D_s/Dt=\partial_t+\vs\cdot\nabla$ the
derivative following the skeleton.
Mixture incompressibility gives
$\nabla\cdot\vs=-\nabla\cdot\mathbf q$. Solid conservation then gives
$D_s\phi_s/Dt=-\phi_s\nabla\cdot\vs=\phi_s\nabla\cdot\mathbf q$.
Since $\phi_f=1-\phi_s$,
{
\begin{equation}
 \frac{D_s\phi_f}{Dt}=-\frac{D_s\phi_s}{Dt}
 =-(1-\phi_f)\nabla\cdot\mathbf q .
 \label{eq:porosity_solid_balance}
\end{equation}}

To evaluate the divergence in Eq.~\eqref{eq:porosity_solid_balance}
we need both components of $\mathbf q$.
In the fluid momentum balance~\eqref{eq:FY-fluid}, we denote
the Brinkman force per unit fluid volume by $\mathbf S$.
We obtain it by dividing the viscous term by $\phi_f$ and scaling
the radial and vertical components by $P_0/L_0$ and
$\epsilon P_0/L_0$, respectively. Solving for the relative
velocity and multiplying by $\phi_f$ gives
\begin{equation}
 \mathbf q=m(\phi_f)\big[\mathbf S-
       (\partial_r p,\epsilon^{-2}\partial_z p)\big],
 \label{eq:relative_flux_full}
\end{equation}
where the dimensionless mobility is
$m(\phi_f)=\phi_f/[\Lambda_f(1-\phi_f)]$.
The factor $\epsilon^{-2}$ arises because the vertical length and
force scales are each $\epsilon$ times their radial counterparts.

Let $\alpha(t)$ be the fluid fraction at a smooth interior
minimum or at a material point on either rigid surface.
At an interior minimum, $\nabla\phi_f=\mathbf 0$.
Thus $\nabla m=\mathbf 0$, and motion of the minimum contributes
nothing to $\dot\alpha$.
At the wall and on the moving sphere, both phases move with
the surface by no slip, so $\mathbf q=\mathbf 0$.
Since $m(\alpha)>0$ for $0<\alpha<1$, the bracket in
Eq.~\eqref{eq:relative_flux_full} vanishes on both surfaces.
Its dot product with $\nabla m$ is therefore zero even if
$\nabla m\ne\mathbf 0$.

Thus $\dot\alpha=D_s\phi_f/Dt$ in both cases. Taking the
divergence of Eq.~\eqref{eq:relative_flux_full} and substituting
into Eq.~\eqref{eq:porosity_solid_balance} gives
\begin{equation}
\begin{aligned}
 \dot\alpha &=(1-\alpha)m(\alpha)
     \big(\mathcal L_\epsilon p-\nabla\cdot\mathbf S\big),\\
 \mathcal L_\epsilon p
   &=\frac{1}{r}\partial_r\!\left(r\partial_r p\right)
     +\epsilon^{-2}\partial_z^2p .
\end{aligned}
\label{eq:porosity_minimum_main}
\end{equation}
Suppose $\alpha(t_i)>0$. As the pores close, assume that
the pressure and viscous terms at the minimum or surface point
satisfy
\[
 \mathcal L_\epsilon p-\nabla\cdot\mathbf S\geq-P_*,
 \qquad t\geq t_i,
\]
where $P_*\geq0$ is a finite constant. For the constant
friction used in our calculations, substituting the mobility
from Eq.~\eqref{eq:relative_flux_full} into
Eq.~\eqref{eq:porosity_minimum_main} gives
$\dot\alpha/\alpha\geq-P_*/\Lambda_f$. Integration yields
\begin{equation}
 \alpha(t)\geq\alpha(t_i)\exp[-P_*(t-t_i)/\Lambda_f].
 \label{eq:porosity_lower_bound_main}
\end{equation}
Under the assumed bound, complete fluid depletion cannot occur
in finite time. For comparison, setting
$F_N=1$ in the Newtonian force law, Eq.~\eqref{eq:newtonian_finite_resistance},
gives $\dot H\sim\nobreak -H/(6\pi)$ as $H\to0$, so the gap decays
exponentially. In the poroelastic layer, the exponential
in Eq.~\eqref{eq:porosity_lower_bound_main} gives a lower bound
on the fluid fraction, which may decrease more slowly.

We can interpret the bound on the pressure and viscous
terms using fluid conservation. At an interior minimum
$\nabla\phi_f=\mathbf 0$, and on either rigid surface the fluid
moves with the surface. In both cases $\dot\alpha$ equals the
rate of change following the fluid. Hence
Eq.~\eqref{eq:fluid_fraction_reduced_formulation} gives
$\dot\alpha=-\alpha\nabla\cdot\vf$. For constant friction,
comparison with Eq.~\eqref{eq:porosity_minimum_main} gives
\begin{equation}
 \mathcal L_\epsilon p-\nabla\cdot\mathbf S
   =-\Lambda_f\,\nabla\cdot\vf .
   \label{eq:divergence_vf}
\end{equation}
Thus the bound $\nabla\cdot\vf\leq P_*/\Lambda_f$ suffices to
exclude finite-time depletion. The derivation of
Eq.~\eqref{eq:porosity_lower_bound_main} does not rely on the
lubrication approximation, although the geometry of the gap in
the final stage of compression is particularly well suited to it.

A commonly used alternative to the permeability implied by
constant friction is the Kozeny--Carman law~\cite{macminn2016large}.
As the pores close, the mobility now decreases as $\phi_f^3$.
Under the same bound on the pressure and viscous terms
in the Kozeny--Carman solution, a similar calculation gives a
lower bound on $\alpha(t)$ that decays algebraically and again
excludes depletion in finite time
(Appendix~\ref{app:porosity_limit}).

\section{Stiff network: finite elastic equilibrium and approach to arrest}
\label{sec:eq_scaling}
We now increase the elastic moduli tenfold, from $\Kcomp=0.060$ to
$0.60$, keeping $\lambda/G$, the applied load, and the other parameters
fixed. How does stiffening the network affect the pressure in
the gap? Can the sphere reach static equilibrium with interstitial
fluid remaining everywhere?

\subsection{Transient approach to elastic arrest}
\label{subsec:elastic_arrest_checkpoints}\label{sec:stiff_results}
\label{subsec:static_force_gap}

As the sphere compresses the stiff network, the growing
elastic resistance slows its approach to the wall [Fig.~\ref{fig:elastic_arrest_history}(a)].
The skeleton takes up an increasing fraction of the applied load as the
hydraulic contribution falls [Fig.~\ref{fig:elastic_arrest_history}(b)].
Both the approach speed and the center pressure decrease
[Fig.~\ref{fig:elastic_arrest_history}(c)].
At $t=40$ the gap is $H=0.678$ and $\min\phi_f=0.412$.
The approach speed has fallen to $U=6.3\times10^{-4}$,
so the sphere has nearly come to a stop. In the last time step,
the elastic and viscous stresses in the skeleton carry
about $97\%$ and $0.3\%$ of the applied load, respectively
(Appendix~\ref{subsec:0717j_material_discretization}).
Figure~\ref{fig:elastic_arrest_history}(b) shows their sum.

Why does the center pressure now fall?
Near the end of the calculation, the net volume rate
$\pi r^2 U$ through a cylinder of fixed radius $r>0$ has fallen
to $1.5\%$ of its initial value. Even close to the axis, the
area $2\pi r h$ available for radial flow retains about two thirds
of its initial value. Thus the mean radial velocity of the mixture
falls sharply. The center pressure depends on how the hydraulic
load is distributed over the sphere. By the last step the hydraulic
load has fallen to about $3\%$ of its initial value, while its
effective area $A_p$ retains about $68\%$
[Eq.~\eqref{eq:pressure_support_area_definition}]. Hence
$p_c=F_{\rm hyd}/A_p$ falls to about $4\%$ of its initial value.

Figure~\ref{fig:elastic_arrest_history}(d) shows how the mean
vertical compression varies with distance from the axis.
A material line initially at radius $\rho$ has its endpoints on the two
rigid surfaces. No slip keeps both endpoints at radius $\rho$, so their
vertical separation decreases by $1-H(t)$. The mean fractional vertical
shortening along that line is therefore
\begin{equation}
 \overline C_z(\rho,t)=\frac{1}{h^\star(\rho)}
 \int_0^{h^\star(\rho)}(1-\partial_Z z)\,dZ
 =\frac{1-H(t)}{1+\rho^2/2}.
 \label{eq:mean_shortening}
\end{equation}
The initially thinner central region undergoes greater fractional
shortening throughout drainage.
At $t=40$ the mean shortening is about $32\%$ on the axis and $6\%$
at the outer rim. Equation~\eqref{eq:mean_shortening} has no
explicit dependence on stiffness. The two networks thus have the same
mean shortening at a given radius and gap. Their local fluid fractions can still differ because
radial deformation also affects the volume of a material element.

We can also determine the equilibrium gap independently of the
time integration. At rest, the viscous stresses and interphase drag
vanish. The fluid momentum balance then gives $\nabla p=\mathbf 0$,
so the condition $p(L)=0$ sets the excess pressure to zero throughout
the gap. Elastic stress alone supports the applied load. Allowing for radial as well as vertical
deformation gives $H_{\rm stat}=0.671$
(Appendix~\ref{subsec:0717j_material_discretization}). At $t=40$
the gap is still decreasing and lies about $1\%$ above this
equilibrium value.

\subsection{Small-strain equilibrium of a stiff network}
\label{subsec:small_strain_equilibrium}

How does the equilibrium gap depend on stiffness?
For sufficiently stiff networks the compression is small,
and we can answer this question analytically in that limit.
We consider the limit $\Kcomp\gg1$, keeping
the initial solid fraction $\phi_0$, the radius $L$, and the
modulus ratio $\lambda/G$ fixed. This limit allows us to expand
the elastic stress about the undeformed state.

Write $\Delta=1-H_{\rm eq}$ for the dimensionless decrease in minimum
gap from the stress-free state.
Linearizing the elastic law gives the compression-positive normal stress
\begin{equation}
 S_{zz}^E=-\Kcomp\,\partial_z u_z
           -\Ls\,r^{-1}\partial_r(ru_r).
 \label{eq:small_strain_normal_stress}
\end{equation}
The reference state is stress free. In the network traction
$N$ [Eq.~\eqref{eq:def_N_fullstress}], the correction
$\phi_s-\phi_0=O(\Delta)$ therefore multiplies a stress that is
itself first order in strain. Thus, we may use $\phi_0$ in the linearized
force balance.

The interior estimate of Sec.~\ref{subsec:lubrication_scaling}
takes a more specific form at small strain.
To first order in strain, we can evaluate displacement gradients
in the reference configuration. The leading-order linear radial
balance is
$\partial_Z^2 u_r=-\epsilon^2(1+\lambda/G)\partial_\rho\partial_Z u_z$.
With $u_r=0$ at both surfaces, a vertical strain of order
$\Delta$ varying on the scale $L_0$ gives
$u_r=O(\epsilon^2\Delta)$ at fixed $\lambda/G$~\cite{ChandlerVella2020}.
The lateral strain term in Eq.~\eqref{eq:small_strain_normal_stress}
is then smaller by $O(\epsilon^2)$. Since $N$ is independent of
height, the leading vertical strain is uniform through the gap.

The lower wall is fixed and the upper surface moves down by $\Delta$.
To leading order in strain and gap aspect ratio,
{
\begin{equation}
 u_z=-\frac{\Delta z}{h^\star(r)},\qquad
 N_E=\phi_0\Kcomp\,\frac{\Delta}{h^\star(r)} .
 \label{eq:small_strain_displacement_traction}
\end{equation}
Integrating the traction over the projected area gives the unit load,
$1=2\pi\phi_0\Kcomp\Delta\int_0^L r\,dr/(1+r^2/2)$.
Hence}
\begin{equation}
 \Delta = 1-H_{\rm eq}\sim
 \frac{1}{2\pi\phi_0\Kcomp\log(1+L^2/2)} .
 \label{eq:small_strain_equilibrium_dimensionless}
\end{equation}
For the same imposed load, layer radius, sphere radius and initial gap,
doubling the compressional modulus therefore halves the leading gap decrease. The resulting $\Delta=O(\Kcomp^{-1})$ justifies the linearization.

\subsection{Column estimate of the stiffness required before depletion}
\label{subsec:column_equilibrium_threshold}

A softer network must undergo greater compression to support
the same load. Can it do so before the pore fluid is depleted on
the axis? To estimate the minimum stiffness required for arrest
at the imposed unit load, we treat the network as a set of vertical
columns. The small radial displacements in
Fig.~\ref{fig:drainage_dynamics_phif}(d)--(f) motivate this
approximation. We assume that each column stays at its initial
radius, retains its cross-sectional area and compresses uniformly
in the vertical direction. We retain the nonlinear elastic law.

For a column compressed from $h^\star$ to $h$, let
$x=h^\star/h$. The fractional vertical compression is
$1-h/h^\star=1-1/x$. Since the cross-sectional area is fixed, the
volume ratio is $J=h/h^\star=1/x$. Solid conservation gives
$\phi_s=\phi_0 x$, where $\phi_0$ is the uniform solid fraction in
the undeformed layer.
To leading order in $\epsilon$, $B_{zz}=x^{-2}$, so
Eqs.~\eqref{eq:kv_full_dim_formulation} and~\eqref{eq:def_N_fullstress}
give the elastic traction
\begin{equation}
 N_E=\phi_0\left[\Gs(x-x^{-1})+\Ls\,x\log x\right].
 \label{eq:NE_column_compact}
\end{equation}

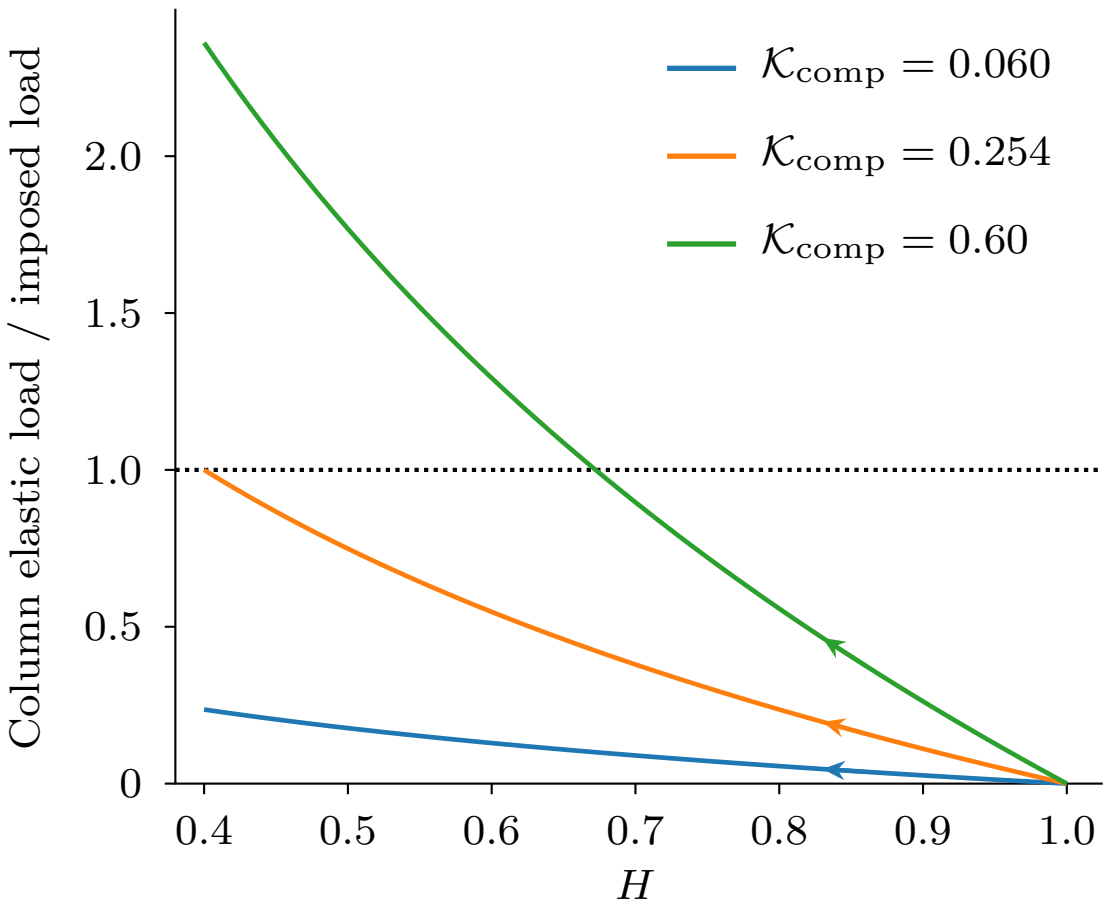
\begin{figure}[!htbp]
\centering
\begingroup
\definecolor{softcurve}{RGB}{31,119,180}
\definecolor{critcurve}{RGB}{255,127,14}
\definecolor{stiffcurve}{RGB}{44,160,44}
\begin{tikzpicture}[x=1.10\columnwidth,y=.24\columnwidth,font=\footnotesize]
  \draw (.38,2.47)--(.38,0)--(1.025,0);
  \foreach \u in {0.4,0.5,0.6,0.7,0.8,0.9,1.0}
    \draw (\u,0)--++(0,-2pt) node[below=1pt] {$\u$};
  \foreach \u in {0,0.5,1.0,1.5,2.0}
    \draw (.38,\u)--++(-2pt,0) node[left=1pt] {$\u$};
  \node[below=13pt] at (.70,0) {$H$};
  \node[rotate=90] at (.278,1.23) {Column elastic load / imposed load};
  \draw[densely dotted,thick] (.38,1)--(1.025,1);
  \foreach \k/\tone/\val/\htleg in
    {0.060/softcurve/0.060/2.28,0.2540735170/critcurve/0.254/2.00,0.60/stiffcurve/0.60/1.72}{
    \begin{scope}[yscale=\k]
      \draw[\tone,line width=.88pt] plot coordinates {
    (0.40,3.93586869) (0.41,3.82546086) (0.42,3.71796308) (0.43,3.61323078)
    (0.44,3.51112985) (0.45,3.41153558) (0.46,3.31433186) (0.47,3.21941040)
    (0.48,3.12667002) (0.49,3.03601608) (0.50,2.94735990) (0.51,2.86061829)
    (0.52,2.77571311) (0.53,2.69257084) (0.54,2.61112226) (0.55,2.53130211)
    (0.56,2.45304878) (0.57,2.37630407) (0.58,2.30101292) (0.59,2.22712319)
    (0.60,2.15458549) (0.61,2.08335293) (0.62,2.01338102) (0.63,1.94462746)
    (0.64,1.87705203) (0.65,1.81061644) (0.66,1.74528419) (0.67,1.68102053)
    (0.68,1.61779225) (0.69,1.55556768) (0.70,1.49431654) (0.71,1.43400989)
    (0.72,1.37462004) (0.73,1.31612046) (0.74,1.25848578) (0.75,1.20169163)
    (0.76,1.14571468) (0.77,1.09053251) (0.78,1.03612361) (0.79,0.98246731)
    (0.80,0.92954375) (0.81,0.87733380) (0.82,0.82581910) (0.83,0.77498194)
    (0.84,0.72480528) (0.85,0.67527269) (0.86,0.62636834) (0.87,0.57807695)
    (0.88,0.53038380) (0.89,0.48327467) (0.90,0.43673582) (0.91,0.39075398)
    (0.92,0.34531633) (0.93,0.30041049) (0.94,0.25602445) (0.95,0.21214663)
    (0.96,0.16876579) (0.97,0.12587108) (0.98,0.08345195) (0.99,0.04149822)
    (1.00,0.00000000)
      };
      \draw[\tone,line width=.8pt,-{Stealth[length=4.2pt,width=3.6pt]}]
         (.86,0.626368336)--(.83,0.774981942);
    \end{scope}
    \draw[\tone,line width=1pt] (.722,\htleg)--(.77,\htleg);
    \node[anchor=west,inner sep=1.8pt] at (.78,\htleg)
       {$\Kcomp=\val$};
  }
\end{tikzpicture}
\endgroup
\caption{Elastic load in the column approximation as the gap $H$ decreases
(arrows), for $\phi_0=0.4$, $\lambda/G=3$, and $L=5/\sqrt{3}$.
The dotted horizontal line marks the
imposed unit load. At the critical stiffness the elastic load reaches
unity at $H=\phi_0$, when the central column runs out of fluid.}
\label{fig:column_equilibrium_threshold}
\end{figure}
The height ratio $x$ is greatest on the axis, where $h^\star=1$
and $h=H$. The central column therefore loses its fluid first, when
$\phi_f=1-\phi_0/H$ reaches zero at $H=\phi_0$. Integrating Eq.~\eqref{eq:NE_column_compact}
over the projected area gives the equilibrium condition
$1=\Kcomp\Ccol(H)$, with
\begin{equation}
\begin{gathered}
\Ccol(H)=\frac{2\pi\phi_0}{\beta+2}
\int_0^b\left[x-x^{-1}+\beta x\log x\right]\,ds,
\end{gathered}
\label{eq:column_capacity}
\end{equation}
where $s=r^2/2$, $b=L^2/2$, $\beta=\lambda/G$ and
$x=(1+s)/(H+s)$. As $H$ decreases from $1$ to $\phi_0$,
$x$ increases at every radius. For $\beta\geq0$, the traction in
Eq.~\eqref{eq:NE_column_compact} increases with $x$ since
$1+x^{-2}+\beta(1+\log x)>0$ for $x\geq1$. Thus the elastic load grows from zero to
$\Kcomp\Ccol(\phi_0)$, and a unique equilibrium with fluid remaining
on the axis exists if and only if
\begin{equation}
 \Kcomp>\Kcritcol,\qquad
 \Kcritcol=\frac{1}{\Ccol(\phi_0)}.
 \label{eq:column_critical_stiffness}
\end{equation}
For the parameters in Table~\ref{tab:simulation_parameter_choices},
$\Ccol(\phi_0)=3.94$ and $\Kcritcol=0.254$
(Fig.~\ref{fig:column_equilibrium_threshold}). At this stiffness
the skeleton first carries the unit load just as the central column
runs out of fluid.

For the stiff network ($\Kcomp=0.60$), the column
estimate $H_{\rm eq}^{\rm col}=0.67226$ exceeds the static gap
with radial deformation, $H_{\rm stat}=0.67057$, by about
$0.25\%$ of $H_{\rm stat}$.
For the soft network ($\Kcomp=0.060$), the columns support only
$24\%$ of the imposed load when the central column runs out of
fluid.
At high stiffness, expanding Eq.~\eqref{eq:column_capacity} about
$H=1$ recovers the small-strain result in
Eq.~\eqref{eq:small_strain_equilibrium_dimensionless}.

The column model sets a minimum gap of $H=\phi_0=0.4$ because
further compression would make the solid fraction on the axis exceed
unity.
In the dynamic calculation for the soft network, however,
fluid remains on the axis even at $H=0.390$
[Figs.~\ref{fig:soft_fine}(a) and~\ref{fig:soft_fine}(b)].
The difference arises from the small outward displacement of the
skeleton near the axis [Fig.~\ref{fig:drainage_dynamics_phif}(f)].
Since $r/\rho\to r_{,\rho}$ and $r_{,Z}=0$ on the axis,
Eq.~\eqref{eq:finite_map_compact} gives $J=r_{,\rho}^2 z_{,Z}$.
The fractional vertical compression $1-z_{,Z}$ averages to
$1-H$ along the axis [Eq.~\eqref{eq:mean_shortening}].
Thus, wherever $z_{,Z}<\phi_0$ on the axis, radial expansion
has supplied the additional volume needed to keep $J>\phi_0$ and
hence $\phi_f>0$.

\section{Conclusions}
\label{sec:discussions}

We studied constant-load squeezing of a rigid sphere through a finite
poroelastic layer as it approaches a planar wall.
We compared two networks whose elastic moduli differ by a
factor of ten. In the stiff network the sphere slows down
and eventually comes to rest at a finite distance from the wall.
As the skeleton takes up the load, the interstitial flow subsides
and the center pressure falls. At small strain, the distance
traveled before arrest is inversely proportional to the
compressional modulus.

In the soft network the sphere continues to descend as
the network approaches local fluid depletion. On the axis the
minimum fluid fraction falls to about $3\%$ of its initial value.
The hydraulic load falls by about $17\%$, while the effective
pressure-bearing area shrinks by about $75\%$. The center pressure
therefore rises to about $3.3$ times its initial value.

Approximating the network by vertical columns undergoing one-dimensional
compression gives an estimate of the minimum stiffness needed for
arrest before local fluid depletion. The estimate separates the two cases
studied here and predicts the equilibrium gap of the stiff network
accurately. In the soft network, a small outward displacement can
leave fluid on the axis even below the limiting gap of the column
model.

At a smooth interior minimum or a material point on either
rigid surface, the fluid fraction stays positive at every finite
time if the divergence of the fluid velocity stays bounded above.
When the combined pressure and viscous term in
Eq.~\eqref{eq:porosity_minimum_main} remains bounded as the pores
close, the lower bound on the fluid fraction decays exponentially
for constant friction and algebraically for the Kozeny--Carman
permeability law.

In the present study, both the sphere and the wall are rigid.
Motivated by studies of confined cells and vesicles and of
soft lubrication
\cite{peng2026fluid,skotheim2005soft,young2026soft,kopecz2026linear},
we are investigating how boundary deformation affects skeleton
compression and fluid drainage.
One application concerns primordial germ cell formation in
\textit{Drosophila}, where membrane buds grow around nuclei
at the posterior pole of the embryo \cite{kilwein2025formation}.
How the cytosol redistributes between the nuclei and the
deforming cortex remains an open question.

Finally,  our calculations allow fluid to drain through a radially fixed
rim. Another open question is how much load the skeleton could support
before local fluid depletion if it were free to spread beyond
its initial radius.

\begin{acknowledgments}
Y.-N.~Y. acknowledges support from the National Science Foundation
(DMS-1951600 and DMS-2510714) and the Flatiron Institute, part of the
Simons Foundation. J.~J.~F. acknowledges financial support from the
Natural Sciences and Engineering Research Council of Canada
(Discovery Grant No.~2024-03982 and Alliance International Grant
No.~586462-23). We used OpenAI's Codex to assist with
manuscript editing, MATLAB code development, and monitoring numerical computations. The authors take responsibility for the content and
conclusions.
\end{acknowledgments}

\bibliography{YoungFeng_refs}

\appendix

\section{Cylinder approaching a wall}
\label{subsec:cylinder_sphere_comparison}
Consider a cylinder with its axis parallel to the wall. We use
dimensional lengths $x$, $H$, and $L$ for the distance from the
centerline, the minimum gap, and the layer half-width, respectively.
All forces are per unit cylinder length. The hydraulic load
is $f_{\rm hyd}=p_c W_p$, where $W_p=2\int_0^L(p/p_c)\,dx$ is the
supporting width and $p_c>0$ is the center pressure.
Suppose the normalized pressure has a fixed shape on the
scale $\sqrt{RH}$ and the layer extends well beyond the region
of appreciable pressure. Then the supporting width scales as
$H^{1/2}$ for a cylinder and the supporting area as $H$ for a
sphere.
In either case the center pressure falls when the fractional loss of
hydraulic load exceeds the fractional contraction of its supporting region.

For a cylinder let $f_0$ be the imposed force per unit length and
$\ell_0=\sqrt{RH_0}$. Write $X=x/\ell_0$,
$\widehat H=H/H_0$, $\widehat L=L/\ell_0$ and $M=\lambda+2G$.
The ratio $M\ell_0/f_0$ measures stiffness relative to the imposed
line load. At small compression the vertical strain is
$-(1-\widehat H)/(1+X^2/2)$. Integrating the elastic traction across
the gap footprint gives
\begin{equation}
\begin{aligned}
\frac{f_E^{(0)}}{f_0}
 &=2\phi_0\frac{M\ell_0}{f_0}(1-\widehat H)
   \int_0^{\widehat L}\frac{dX}{1+X^2/2}\\
 &=2\sqrt{2}\phi_0\frac{M\ell_0}{f_0}(1-\widehat H)
   \arctan(\widehat L/\sqrt{2}) .
\end{aligned}
\label{eq:cylinder_small_strain_force}
\end{equation}
At fixed line load, the gap reduction is inversely proportional to $M$.
When $\ell_0\ll L\ll R$, the cylinder load at fixed compression
approaches a width-independent value. The sphere load depends
logarithmically on the layer radius.

At finite compression, integrate the column traction in
Eq.~\eqref{eq:NE_column_compact} across the layer width to obtain
$f_E^{\rm col}/f_0=(M\ell_0/f_0)\mathcal C_{\rm cyl}$, with
$\beta=\lambda/G$ and

\begin{equation}
\begin{gathered}
\mathcal C_{\rm cyl}(\widehat H)
=\frac{2\phi_0}{\beta+2}\int_0^{\widehat L}
\left[\zeta-\zeta^{-1}+\beta\zeta\ln\zeta\right]dX,\\
\zeta=\frac{1+X^2/2}{\widehat H+X^2/2}.
\end{gathered}
\label{eq:cylinder_column_capacity}
\end{equation}
For $G>0$ and $\lambda\ge0$ the load increases as $\widehat H$ falls.
The center column first depletes at $\widehat H=\phi_0$. Elastic balance
precedes depletion if $M\ell_0/f_0>1/\mathcal C_{\rm cyl}(\phi_0)$.

\begingroup
\section{Shear stress in the skeleton}
\label{app:skeleton_shear}

We consider an initially undeformed skeleton at fixed $r$
away from the rim over a time interval of order unity. As
$\epsilon\to0$, we assume uniform bounds on $\mathbf F$, the
phase velocities, their first spatial derivatives in scaled
coordinates and $\partial_r p$. We also assume that the weighted
normal stresses $\phi_s\sigma_{s,ii}$ and their radial derivatives
are bounded for $i=r,\theta,z$. We take $\Gs$, $\Vs$, $1/\Vs$ and
$\Lambda_f$ to be bounded. Since $\Vs=\epsilon^2/\Pi_\eta$,
this ordering takes $\Pi_\eta$ to be of order $\epsilon^2$. Then $J$ is bounded, so
$\phi_s=\phi_0/J$ stays bounded away from zero
[Eq.~\eqref{eq:solid_volume_map_dim_formulation}].

Write $v=v_{s,r}$, $w=v_{s,z}$ and $T=\phi_s\sigma_{s,rz}$.
Equation~\eqref{eq:kv_full_dim_formulation} gives
\begin{equation}
 T=\phi_s\big[\Gs B_{rz}
      +\Vs(\epsilon^{-1}\partial_z v+\epsilon\partial_r w)\big].
 \label{eq:shear_height_bound}
\end{equation}
No slip requires $v=0$ at both surfaces. By Rolle's theorem,
$\partial_z v=0$ at some height $z_*$ between them. There $T(z_*)=\phi_s(z_*)\Gs B_{rz}(z_*)+
O(\epsilon)$. With bounded radial and hoop stresses and
$\Lambda_s/\Pi_\eta=\Lambda_f=O(1)$,
Eq.~\eqref{eq:solid_mom_nd_fullstress} gives
$\partial_z T=O(\epsilon)$. Put
$M(r,t)=\max_{0\le z\le h(r,t)}|B_{rz}|$.
Integrating from $z_*$ to $z$ yields
{
\[
 \begin{aligned}
 |T(z)|&\le |T(z_*)|+
    \left|\int_{z_*}^{z}\partial_\zeta T\,d\zeta\right|\\
       &\le \Gs M(r,t)+C\epsilon,
 \end{aligned}
\]
since $0<\phi_s\le1$ and $h=O(1)$. We take $C$ large enough for the
bounds below, independent of $z$, $\epsilon$ and time on the fixed
interval considered.\par}
Solving Eq.~\eqref{eq:shear_height_bound} for $\partial_z v$
introduces a factor $\epsilon/(\phi_s\Vs)$. For bounded
$\Gs$, $\Vs$ and $1/\Vs$, the lower bound on $\phi_s$, the stress
estimate and $v(r,0,t)=0$ give
\begin{equation}
 |\partial_z v|+|v|\le C\epsilon[M(r,t)+\epsilon].
 \label{eq:shear_rate_bound}
\end{equation}

Differentiating Eq.~\eqref{eq:skeleton_history_kinematics_reduced_formulation}
with respect to the material coordinates and using
$\mathbf B=\mathbf F\mathbf F^{\mathsf T}$ gives
\begin{equation}
\begin{aligned}
 (\partial_t+w\partial_z)B_{rz}
  &= (\partial_r v+\partial_z w)B_{rz}
       +\epsilon^{-1}B_{zz}\partial_z v\\
  &\quad+\epsilon B_{rr}\partial_r w-v\partial_r B_{rz}.
\end{aligned}
 \label{eq:shear_evolution}
\end{equation}
By Eq.~\eqref{eq:shear_rate_bound}, the right-hand side is bounded
in magnitude by $C[M(r,t)+\epsilon]$.

We have included radial advection in this bound, so we
integrate the left-hand side at fixed $r$.
For any final height $z_f\in[0,h(r,t)]$, trace the path
$\dot\zeta(\tau)=w(r,\zeta(\tau),\tau)$ back from $\zeta(t)=z_f$
at fixed $r$. Both boundaries satisfy this equation
[Eq.~\eqref{eq:normal_bc_fullstress}], so the path stays in the gap.
Integrating Eq.~\eqref{eq:shear_evolution} along this path
from $B_{rz}=0$ at $\tau=0$ gives
\begin{equation}
 |B_{rz}(r,z_f,t)|\le C\int_0^t [M(r,\tau)+\epsilon]\,d\tau .
 \label{eq:shear_history_bound}
\end{equation}
The right-hand side is independent of $z_f$, so we may replace
the left-hand side by its maximum $M(r,t)$.
Gr\"onwall's inequality now gives
$M(r,t)\le\epsilon(e^{Ct}-1)=O(\epsilon)$ for $t=O(1)$.
Equation~\eqref{eq:shear_rate_bound} then gives
$\partial_z v=O(\epsilon^2)$, proving Eq.~\eqref{eq:normal_shear_scale_p2}.
For $T$ varying on the radial scale $L_0$, the shear term
$\epsilon r^{-1}\partial_r(rT)$ in
Eq.~\eqref{eq:normal_skeleton_scaled_p2} is $O(\epsilon^2)$,
including on the axis where $T$ vanishes by symmetry.
\par
\endgroup

\section{Numerical method and verification}
\label{app:semi_discrete_solution}
\subsection{Evolution of the gap and the two phases}
\label{subsec:0717j_material_discretization}
A triangular mesh follows the skeleton. On each triangle $T$, the
piecewise-linear map $(\rho,Z)\mapsto(r_h,z_h)$ has meridional
gradient $A_T$. Conservation of solid volume gives
\begin{equation}
J_T=\det(A_T)\frac{r_h}{\rho},\;\;
\phi_s=\frac{\phi_s^\star}{J_T},\;\;
r_h\phi_s=\frac{\phi_s^\star\rho}{\det(A_T)}.
\label{eq:0717j_pushforward_identity}
\end{equation}
At a vertex on the axis we use $(A_T)_{11}$ for the hoop
stretch $r_h/\rho$. To find the extrema of $\phi_f$, we evaluate
it separately in each triangle at its three vertices. Adjacent
triangles may give different values at a shared vertex. For uniform
reference solid fraction, $r_h\phi_s$ is affine on each deformed
triangle. Integrating $2\pi r_h\phi_s$ over the portions of the
triangles inside a fluid cell gives its solid volume. Subtracting
this from the cell volume gives the fluid volume.

Skeleton velocities are linear on triangles, and radial fluid velocity
is bilinear on quadrilaterals in $(r,z/h)$.
We solve for the mean pressure on each annulus. Since
$ds=r\,dr$ for $s=r^2/2$, an area mean is an ordinary mean in $s$.
To find the pressure at each radial node except the rim, we fit a
quadratic in $s$ to the means on three neighboring annuli, using the
first three at the axis. We set $p(L)=0$. The two edge pressures
and the mean then determine a quadratic on each annulus. This gives a
continuous pressure with $\partial_r p(0)=0$.
The traction $N$ is piecewise linear in $r$.
For each radial node $i$ and material layer $j$, we use
the piecewise-linear hat function of the reference radius $\rho$
centered at node $i$, restricted to layer $j$. Denote its value at
the current position by $\psi_{ij}$. On the deformed layer
$\Omega_h$ we impose
{
\begin{equation}
 \int_{\Omega_h}\!\psi_{ij}
   (\sigma_{s,zz}^E+\sigma_{s,zz}^V+N/\phi_s)\,2\pi r\,dr\,dz=0 .
 \label{eq:0717j_weak_normal_closure}
\end{equation}
Here $E$ and $V$ denote the elastic and viscous contributions.\par}

At each time step we solve for the velocities, pressure and traction under
the imposed load, then advance
the material nodes and the gap by forward Euler. Let $W_{ij}$ be the
fluid volume in annulus $i$ and height interval $j$, and
$Q^f_{i+1/2,j}$ the outward volume rate through its outer radial face.
The imbalance after radial transport is
\begin{equation}
 R_{ij}=W_{ij}^{n+1}-W_{ij}^n+
 \Delta t(Q^f_{i+1/2,j}-Q^f_{i-1/2,j}).
 \label{eq:0717j_column_residual}
\end{equation}
Starting at the impermeable lower wall, $-\sum_{\ell=1}^j R_{i\ell}$
gives the fluid volume transported upward relative to the moving
upper face of cell $(i,j)$ during the step.
Impermeability at the sphere requires $\sum_j R_{ij}=0$ in
each annulus. We introduce one correction per annulus in the
depth-integrated mixture balance and recompute the mechanical
solution and trial geometry. For an annulus of area $A_i$, we
subtract $\sum_j R_{ij}/(A_i\Delta t)$ from its correction,
switching to damped Newton iterations if the residual decreases
too slowly. We accept the balance when the largest absolute
residual per unit area and time is at most
$10^{-8}\max(|U|,U_{\rm ref})$, where $U_{\rm ref}\simeq0.00533$
sets the tolerance at low speeds.
We check the mixture balance independently by integrating the
solid transport across the moving cell faces.
We reduce the time step if volume, positivity or gap-change checks
fail. Each step gives the pressure and speed at its beginning
and the updated geometry at its end. A separate evaluation at a
fixed final geometry gives the terminal speed for the stiff network.

{
To separate the skeleton load in
Fig.~\ref{fig:elastic_arrest_history}(b) into elastic and viscous
contributions, let
$S_{zz}^j=-\sigma_{s,zz}^j$ for $j=E,V$. Dividing
$N=\phi_s(S_{zz}^E+S_{zz}^V)$ by $\phi_s$ and integrating over
height gives $N=N_E+N_V$ with
\begin{equation}
 N_j=\frac{\int_0^h S_{zz}^j\,dz}{\int_0^h \phi_s^{-1}\,dz},
 \qquad F_j=2\pi\int_0^L N_j\,r\,dr .
 \label{eq:elastic_support_compact}
\end{equation}
To estimate $F_E$ on the mesh, we hold the deformation
fixed, set $U=v_{s,r}=0$ and solve
Eq.~\eqref{eq:0717j_weak_normal_closure} for the interior vertical
velocity and the traction. With no radial motion, the
viscous normal stress is proportional to $\partial_z v_{s,z}$.
Its integral across the gap vanishes because the vertical velocity
is zero at both surfaces. Integrating the resulting traction over
the projected area gives our estimate of $F_E$. We then take
$F_V=F_{\rm skel}-F_E$.

To check normal balance locally, we evaluate the residual
$\sigma_{s,zz}^E+\sigma_{s,zz}^V+N/\phi_s$
before averaging as in Eq.~\eqref{eq:0717j_weak_normal_closure}. Near
$t=40$ its maximum absolute value is $0.012$ and its volume-weighted
root-mean-square value is $0.0019$ on the pressure scale.

We also solve directly for static equilibrium of the stiff network.
Setting both phase velocities and the excess pressure to zero, we
solve the radial and normal elastic balances for the skeleton map
and adjust $H$ until the upper-wall reaction balances the unit load.
This independent check uses biquadratic elements with 65 nodes per
direction, four Gauss points per coordinate and the same displacement
constraints as in the transient problem. A damped Newton iteration
starts from the column solution and requires $J>\phi_0$ at integration
points. For $\Kcomp=0.60$ it gives $H_{\rm stat}=0.671$, with minimum
sampled fluid fraction $0.405$ and assembled residual below
$2\times10^{-13}$.\par}

\subsection{Numerical verification}
\label{subsec:0717j_archived_verification}
\label{subsec:0717j_production_verification}
{
To check the spatial discretization, we compare the numerical
solution at $t=0.2$ with a manufactured
solution~\cite{Roache2002Manufactured,OberkampfRoy2010Verification}.
We use the dimensional equations with the outer radius as the unit
of length. For an approach speed $U=0.025$, we prescribe the gap
and pressure over $0\le r\le 1$ as
\[
 h=0.4-Ut+\frac{r^2}{8},\qquad p=2(1+0.1t)(1-r^2).
\]
To give the skeleton unequal radial and hoop stretches, we
impose a radial deformation before the test begins. In this test
$(\rho,Z)$ label the material before that deformation. At time $t$
the point at $(r,z)$ satisfies
\[
 \rho=r[1+0.06(1-r^2)],\qquad
 \eta\equiv\frac{z}{h}=\frac{Z}{h^\star(\rho)},
\]
where $h^\star(\rho)=0.4+\rho^2/8$. Each skeleton point retains
its radius $r$ and relative height $\eta$ as the gap narrows,
so $\vs=(0,-U\eta)$. We prescribe a nonuniform reference solid
fraction and obtain the current fraction from
Eq.~\eqref{eq:solid_volume_map_dim_formulation},
\[
\begin{aligned}
 \phi_s^\star&=0.30[1+0.12\rho^2+0.18\eta(1-\eta)],\\
 \phi_s&=\phi_s^\star\,\frac{h^\star(\rho)}{h}
                       \frac{\rho}{r}\frac{d\rho}{dr}.
\end{aligned}
\]
We use the volume average of $\phi_s^\star$ on each reference
triangle in the numerical calculation.

To satisfy mixture incompressibility, we prescribe a streamfunction
$\Psi$ for the mixture velocity $\vm$. The fluid velocity then
follows from $\vm=\phi_s\vs+\phi_f\vf$,
\[
\begin{aligned}
 \Psi&=\tfrac12 Ur^2\eta^2(3-2\eta),\\
 \vm&=\frac{1}{r}(\partial_z\Psi,-\partial_r\Psi),\qquad
 \vf=\frac{\vm-\phi_s\vs}{1-\phi_s}.
\end{aligned}
\]
Both phases satisfy no slip and impermeability at the wall and sphere.

\par}

\begin{table}[!htbp]
\centering\small
\setlength{\tabcolsep}{4.3pt}
\begin{tabular}{lrrr}\toprule
Quantity & $17\times17$ & $33\times33$ & $65\times65$\\\midrule
Pressure means & 0.02776 & 0.009942 & 0.004202\\
Fluid radial velocity & 0.2851 & 0.07102 & 0.02150\\
Solid vertical velocity & 0.5708 & 0.2077 & 0.08440\\
Solid radial velocity & 0.1286 & 0.03601 & 0.01099\\
Normal traction & 1.302 & 0.4595 & 0.1637\\
Approach speed & 0.5355 & 0.1989 & 0.08227\\
Solid fraction & 0.3579 & 0.1790 & 0.08953\\\bottomrule
\end{tabular}
\caption{Errors (\%) in the manufactured solution test at
$t=0.2$. Grid sizes give the number of nodes in each direction.}
\label{tab:0717j_archived_mms}
\end{table}

{
With $(\mu_e,\eta_s,\lambda_v)=(0.8,1.1,0.2)$,
$(G,\lambda)=(1.4,1.7)$ and $\xi_d=0.3$, we substitute these
fields into the dimensional forms of the two radial
lubrication balances and the vertical skeleton balance. We add
body forces that cancel the analytical residuals. The vertical
force allows $\phi_s\sigma_{s,zz}$ to vary with height. We therefore
evaluate the traction at the sphere and calculate the applied load
using Eq.~\eqref{eq:kv_full_dim_formulation},
\[
 N=-[\phi_s\sigma_{s,zz}]_{z=h},\qquad
 F_0=2\pi\int_0^1(p+N)\,r\,dr .
\]
We impose $F_0$ and solve for the approach speed, pressure,
radial fluid velocity, skeleton velocity and traction.

Table~\ref{tab:0717j_archived_mms} gives the errors on three
successively refined grids.}
For each nonzero field we divide the weighted $L^2$ norm
of the error by that of the prescribed field. We use
annular areas for pressure, volume quadrature weights for velocities
and solid fraction, and radial load weights for traction. Since the
prescribed radial skeleton velocity vanishes, we divide its error
norm by $U$ times the square root of the domain volume. For the
speed and the pointwise pressure on the axis, we divide the absolute
error by the corresponding prescribed magnitude.
All seven errors decrease on both refinements. The
largest error on the $33\times33$ grid is $0.46\%$ in normal traction.
The solid fraction error halves when the mesh spacing halves.
The reconstructed axis pressure shows no monotone trend, with
pointwise errors of $0.0143\%$, $0.000302\%$ and $0.00204\%$,
respectively.

We next check conservation and time-step sensitivity in the
drainage calculations.
In each moving cell we add the net outward transport of both
phases to the change in cell volume and divide the absolute imbalance
by the larger of the old and new volumes. The maximum over cells
and time steps was below $1.4\times10^{-10}$ in both $33\times33$
calculations. For each phase we also compare its total volume with
its initial volume, adding the cumulative outflow at the rim for
the fluid. The absolute imbalances divided by the respective
initial phase volumes stayed below $10^{-12}$.
We restarted each calculation at $t=35$ and halved the time step
from $0.003125$ to $0.0015625$.
The comparison runs end at $t=35.625$, before the soft
network reaches the cutoff at $t=36.14$.
Table~\ref{tab:late_timestep_corrected} summarizes the differences.

\begin{table}[!htbp]\centering\small
\begin{tabular}{lrr}\toprule
Quantity & Stiff (\%) & Soft (\%)\\\midrule
Gap & $5.76\times10^{-6}$ & $3.65\times10^{-5}$\\
Approach speed & $3.69\times10^{-4}$ & $1.34\times10^{-4}$\\
Center pressure & $3.50\times10^{-4}$ & $2.06\times10^{-4}$\\
Hydraulic load & $3.59\times10^{-4}$ & $7.19\times10^{-6}$\\
Minimum fluid fraction & $8.22\times10^{-6}$ & $1.55\times10^{-3}$\\\bottomrule
\end{tabular}
\caption{Time-step sensitivity in the drainage calculations
on the $33\times33$ grid.
We compare the two time steps at the $200$ common step
beginnings from $t=35$ to $35.621875$. At each time we divide the
absolute difference by the magnitude of the half-step result.
We report the largest percentage for each quantity.
The maximum pressure occurs on the axis in both networks.}
\label{tab:late_timestep_corrected}\end{table}

{\widowpenalty=10000
For the soft network we used $17$, $33$ and $65$ nodes per
direction at $\Delta t=0.003125$. We compare the two finer grids
using the $33$-node values as reference. Over the $11\,477$ common
steps the largest differences are $0.048\%$ in
the gap and $0.0054\%$ in the hydraulic load. The last common
load evaluation is at $t=35.8625$.
At the last common configuration ($t=35.865625$), the
minimum fluid fractions on the $17$-, $33$- and $65$-node grids
are $0.020997$, $0.021351$ and $0.019997$, respectively.
The minimum varies nonmonotonically with refinement and differs
by $6.34\%$ between the two finer grids.
At $\min\phi_f=0.020$, linear interpolation gives differences
of $0.31\%$ in time and $0.21\%$ in gap between these
two grids.\par
The minimum fluid fraction is thus more sensitive to
mesh spacing than the gap or the hydraulic load as the pores
close. We stop the $33\times33$ calculation when the minimum
first falls to or below $0.018$, or $3\%$ of its initial value.\par}

\vspace{0.9\baselineskip}
\section{Fluid depletion for Kozeny--Carman permeability}
\label{app:porosity_limit}
\label{subsec:porosity_material_balance}
Let $k_{\rm const}$ and $k_{\rm KC}$ denote the permeabilities
for constant friction and the Kozeny--Carman law. The dimensionless
mobility is $m=\mu_e k/(\mu_f H_0^2)$, where $\mu_f$ is the pore-fluid
viscosity. We match the two laws at the initial fluid
fraction $\phi_{f0}=1-\phi_0$, where $k=k_0$ and $m=m_0$.
Then $k/k_0=m/m_0$, and

\begin{equation}
\begin{aligned}
\frac{k_{\rm const}}{k_0}
 &=\frac{\phi_f}{\phi_{f0}}\frac{1-\phi_{f0}}{1-\phi_f},\\
\frac{k_{\rm KC}}{k_0}
 &=\left(\frac{\phi_f}{\phi_{f0}}\right)^3
   \left(\frac{1-\phi_{f0}}{1-\phi_f}\right)^2.
\end{aligned}
\label{eq:porosity_KC_main}
\end{equation}
At a smooth interior minimum or at a point on either rigid
surface, the factor multiplying the pressure and viscous
terms in Eq.~\eqref{eq:porosity_minimum_main} is now
{
\[
 (1-\alpha)m_{\rm KC}(\alpha)
 =\frac{m_0(1-\phi_{f0})^2}{\phi_{f0}^3}
   \frac{\alpha^3}{1-\alpha}.
\]
Suppose $0<\alpha(t)\leq\bar\alpha<1$ for $t\geq t_i$ while
the pores close. If $\mathcal L_\epsilon p-\nabla\cdot\mathbf S
\geq-P_*$ along the path, then
\[
 \dot\alpha\geq-C\alpha^3,\qquad
 C=\frac{P_*m_0(1-\phi_{f0})^2}{\phi_{f0}^3(1-\bar\alpha)} .
\]
Integrating $d(\alpha^{-2})/dt\leq2C$ gives
\begin{equation}
 \alpha(t)\geq[\alpha(t_i)^{-2}+2C(t-t_i)]^{-1/2}.
 \label{eq:kc_positive_bound}
\end{equation}
This lower bound stays positive at every finite time.

How rapidly would the combined term have to grow in magnitude
for depletion to occur in finite time? Suppose that along the path
$\mathcal L_\epsilon p-\nabla\cdot\mathbf S\sim-B\alpha^{-\gamma}$
with $B>0$ as $\alpha\to0$. Since $(1-\alpha)m_{\rm KC}(\alpha)$
scales as $\alpha^3$, the time to reach zero from a small
$\alpha_i=\alpha(t_i)>0$ scales as
$\int_0^{\alpha_i}\alpha^{\gamma-3}\,d\alpha$. Under this assumption
the integral is finite only for $\gamma>2$.}
For a model admitting zero porosity, see
Jannesari et al.~\cite{Jannesari2026ZeroPorosity}.

\end{document}